\documentclass[letterpaper,twocolumn,10pt]{article}
\usepackage{usenix2019_v3}

\usepackage{amsmath}

\usepackage{algorithmic}
\usepackage{graphicx}
\usepackage{textcomp}
\usepackage{xcolor}
\usepackage{hyperref}

\usepackage[normalem]{ulem}
\usepackage[utf8]{inputenc}
\usepackage[T1]{fontenc}
\usepackage{paralist}

\usepackage{tikz}
\usepackage{comment}
\usepackage{multirow}
\usepackage{array}
\usepackage{longtable}
\usepackage[font=small,format=plain,labelfont=bf,textfont=bf]{caption}
\usepackage{subcaption}
\usepackage{algorithmic}
\usepackage{graphicx}
\usepackage{soul}
\usepackage{balance}
\usepackage{tabularx}
\usepackage{mdframed}   
\usepackage{minted}
\usepackage{float}
\usepackage{booktabs}
\usepackage{makecell}

\usepackage{enumitem}
\setlist{nosep}
\usepackage{xpatch}
\xapptocmd\normalsize{%
 \abovedisplayskip=0pt plus 1pt minus 1pt
 \abovedisplayshortskip=0pt plus 1pt
 \belowdisplayskip=0pt plus 1pt minus 1pt
 \belowdisplayshortskip=1pt plus 1pt minus 1pt
}{}{}

\setminted{
linenos=true,
autogobble,
}

\newenvironment{ccode}
{\minted[escapeinside=@@,xleftmargin=15pt,fontsize=\scriptsize,baselinestretch=0.9]{C}}
{\endminted}

\newcommand{\sys}[0]{PACE}
\newcommand{\syslong}[0]{PCIe Arbitration for Co-located Execution}
\newcommand{\syscpu}[0]{PACE-CPU}
\newcommand{\sysgpu}[0]{PACE-GPU}
\newcommand{\cic}[0]{CiT}
\newcommand{\gic}[0]{GiT}

\newcommand{\running}[1]{\noindent\textbf{#1.}}
\newcommand{\ignore}[1]{}

\ifdefined\COMMENTS
    \newcommand{\rtodo}[1]{\textcolor{red}{\textbf{#1}}}
    \newcommand{\todo}[1]{\textcolor{red}{\textbf{TODO: #1}}}
    \newcommand{\simon}[1]{\textcolor{red}{\textbf{SP: #1}}}
    \newcommand{\aditya}[1]{\textcolor{violet}{\textbf{AdityaK: #1}}}
    \newcommand{\nt}[1]{{\textcolor{blue}{#1}}}
    \newcommand{\remove}[1]{{\textcolor{red}{\st{#1}}}}
\else
    \newcommand{\todo}[1]{}
    \newcommand{\rtodo}[1]{#1}
    \newcommand{\simon}[1]{}
    \newcommand{\aditya}[1]{}
    \newcommand{\nt}[1]{{#1}}
    \newcommand{\remove}[1]{}
\fi

\begin{document}

\date{}

\title{\Large \bf PACE: PCIe Arbitration for Co-located GPU Execution}

\author{
{\rm Aditya K Kamath\thanks{Now at Google.}}\\
University of Washington\\
akkamath@cs.washington.edu
\and
{\rm Arvind Krishnamurthy}\\
University of Washington\\
arvind@cs.washington.edu
\and
{\rm Simon Peter}\\
University of Washington\\
simpeter@cs.washington.edu
}

\maketitle

\begin{abstract}
High GPU demands and expenses cause operators to frequently co-locate applications to improve GPU utilization.
There is currently no effective method to arbitrate the PCIe link, which connects the GPU and CPU, across applications --- a critical point of contention when applications use large CPU memory to store data and stream across PCIe.

We present \sys{}, \syslong{}, which divides PCIe bandwidth across concurrent GPU applications.
Arbitrating PCIe is difficult, as GPU-initiated accesses to CPU memory are fine-grained loads/stores indistinguishable from GPU memory accesses, and CPU-initiated transfers must adhere to stream semantics.
\sys{} consists of two parts, \sysgpu{} and \syscpu{}, managing accesses from the GPU and CPU, respectively, and handling the intricacies of each.

\sysgpu{} gates GPU-initiated accesses using credits and a few monitor GPU threads that arbitrate bandwidth at microsecond scales.
\syscpu{} uses a server process that arbitrates PCIe requests while preserving CUDA stream semantics, splitting large transfers into smaller chunks so a high-priority copy never waits long behind a lower-priority one.
We provide a library interposer and an LLVM recompilation pass using taint tracking, allowing integration with applications without manual code rewriting.

\sys{} lets a latency-critical DLRM inference engine co-locate with a GNN training framework while staying within the required SLO, improving p50 and p99 inference latencies by \rtodo{$1.9\times$} and \rtodo{$3.8\times$} compared to MPS co-location.
\sys{} also improves the throughput of an offloaded LLM inference framework by \rtodo{73\%} when co-located with a PCIe-intensive process, reaching within \rtodo{5\%} of isolated performance.
\end{abstract}

\section{Introduction}
GPUs are expensive to acquire and power~\cite{Splitwise:ISCA:2025}, yet industry reports show they are severely underutilized for production workloads~\cite{lithos:sosp:2025,AntMan:OSDI:2020,Philly:ATC:2019}.
Operators recover this capacity by co-locating applications on the same GPU. Solutions such as Multi-Process Service (MPS)~\cite{nvidia:mps}, Multi-Instance GPU (MIG)~\cite{nvidia:mig}, and LithOS~\cite{lithos:sosp:2025} provision compute and memory, but ignore the shared PCIe link between the GPU and CPU.

This is fine when PCIe transfers are brief bursts at kernel boundaries amortized over long-running computation, but GPU applications increasingly keep data in CPU DRAM and fetch it across PCIe on demand~\cite{FlexGen:ICML:2023, Legion:ATC:2023, dlrm:arxiv, ugache:SOSP:2023, vllm_host_offload}, either by directly accessing data via loads and stores or by DMA.
This causes applications to throttle one another.
Applications on separate GPUs behind a PCIe switch also face contention~\cite{Li:TPDS:2020}.

We found that a Deep Learning Recommendation Model (DLRM)~\cite{dlrm:arxiv} inference server had, on average, only \rtodo{$43\%$} compute-unit utilization.
When co-locating a Graph Neural Network (GNN) training framework~\cite{Legion:ATC:2023} using MPS to raise GPU utilization, PCIe interference led the DLRM p99 latency to increase from \rtodo{15}ms to \rtodo{147}ms, violating a 60ms latency SLO~\cite{mlperfrules}~(\autoref{subsec:eval:dlrm}).
Similarly, a single PCIe-intensive neighbor reduced the throughput of FlexGen~\cite{FlexGen:ICML:2023}, an offloaded LLM inference framework, to \rtodo{55\%} of isolated, even when FlexGen was given top priority through MPS (\autoref{subsec:eval:flexgen}), showing that targeted PCIe arbitration is necessary.
Existing remedies sidestep the problem: cluster schedulers avoid co-locating PCIe-heavy applications~\cite{MIG_PCIe:HPCAsia:2025}, and node-level schedulers only handle CPU-issued transfers through coarse classes~\cite{Baymax:ASPLOS:2016, GUST:CIDR:2026}.

What we need is contention-aware sharing, akin to how an OS timeshares IO devices: an application uses the full link when uncontended, while system policy arbitrates traffic under contention, all without needing manual code rewrite.
Existing OSes do this via kernel mediation, where an IO scheduler queues, reorders, and rate-limits IO.
\nt{Unlike OSes, we do not need to enforce
protection.
Our target is operators co-locating their own workloads to raise GPU utilization, so we assume applications cooperate (\autoref{subsec:applicability}).}
PCIe traffic crosses the link either as GPU-initiated loads and stores, which suit small transfers ($\leq$ 4MB) but need many parallel accesses to saturate the link, or as CPU-initiated DMA transfers, which are efficient for large transfers but have a DMA setup cost.

Building an arbitration layer for both is hard for three reasons.
First, GPU-initiated loads and stores are indistinguishable from HBM accesses at the ISA level, and are issued from within running GPU kernels where the CPU cannot intervene.
Second, the hardware offers no control: 
GPUs expose only a single priority class, neither the copy engines nor CUDA offer per-process rate limits or priorities for transfers, and an issued transfer cannot be paused or preempted.
Control must therefore happen \emph{before} issue, at small timescales, without eroding the bandwidth being shared.
Third, CPU-initiated transfers are submitted by applications through CUDA streams, which guarantee asynchronous, in-order execution.
An arbitrator must preserve these semantics despite having limited visibility into the streams~(\autoref{subsec:bg:cpu_gpu}).

We present \sys{}, a dynamic PCIe arbitration layer for GPU applications that addresses these issues, drawing on multi-kernel OS design~\cite{Multikernel:SOSP:2009, Caladan:OSDI:2020} and datacenter transport~\cite{homa:SIGCOMM:2018, fastpass:SIGCOMM:2014}.
For GPU-initiated accesses, applications draw from credit pools that a lightweight monitor rebalances as link usage changes.
For CPU-initiated transfers, applications forward requests to a central server process that issues them to the copy engine in chunks, using a non-blocking client-server protocol that maintains each client's stream ordering, preserving both application correctness and compute-transfer overlap.
An LLVM recompilation pass uses taint tracking~\cite{taint_eraser:SOSR:2011, dynamic_taint:NDSS:2005} to find GPU loads/stores that touch CPU memory and routes them through \sys{}, while dynamic linking reroutes CUDA calls to our API, avoiding manual application rewrite.

In summary, we make the following contributions:
\begin{compactitem}[\labelitemi]
    \item We present \sys{}'s design and how it arbitrates PCIe bandwidth for both CPU- and GPU-initiated transfers, discussing \sysgpu{}'s credit gating for GPU accesses, and \syscpu{}'s CUDA stream-preserving arbitration with chunking for CPU-initiated transfers, with supported policies.
    \item We provide a taint-tracking-based LLVM tool and a dynamic interposition library to integrate \sys{} into existing applications without code changes.
    \item \sys{} allows a latency-critical DLRM~\cite{dlrm:arxiv} inference engine to be co-located with GNN training~\cite{Legion:ATC:2023} and remain within the required latency SLO, while MPS does not. We demonstrate \rtodo{$1.9\times$} and \rtodo{$3.8\times$} speedup for p50 and p99 latencies with DLRM when co-located with GNN training and \rtodo{73\%} higher throughput for FlexGen co-located with a PCIe-intensive process compared to MPS.
\end{compactitem}

\section{Background}

In this section we review the GPU execution hierarchy, discuss methods of PCIe transfers, show how PCIe contention hurts co-location, then explain why it is difficult to arbitrate.

\subsection{GPU-PCIe Data Access Architecture}\label{subsec:bg:cpu_gpu}

The GPU is a hierarchically organized system, supporting scales of hundreds of thousands of parallel threads.
The main processor is a \textit{Streaming Multiprocessor (SM)}, with current GPUs containing over a hundred SMs.
GPU programming environments, like CUDA, expose a software hierarchy, the smallest unit of which is a thread. 
A group of 32 threads is a \textit{warp}, which executes in lockstep.
A \textit{thread block (TB)} is a group of warps that run within a single SM.
A \textit{kernel} is a function invoked by the CPU that runs on the GPU, for which the programmer specifies the parameters and TBs.
The CPU is often called the \textit{host} and the GPU the \textit{device}. 

\begin{figure}
    \centering
    \includegraphics[width=0.9\linewidth]{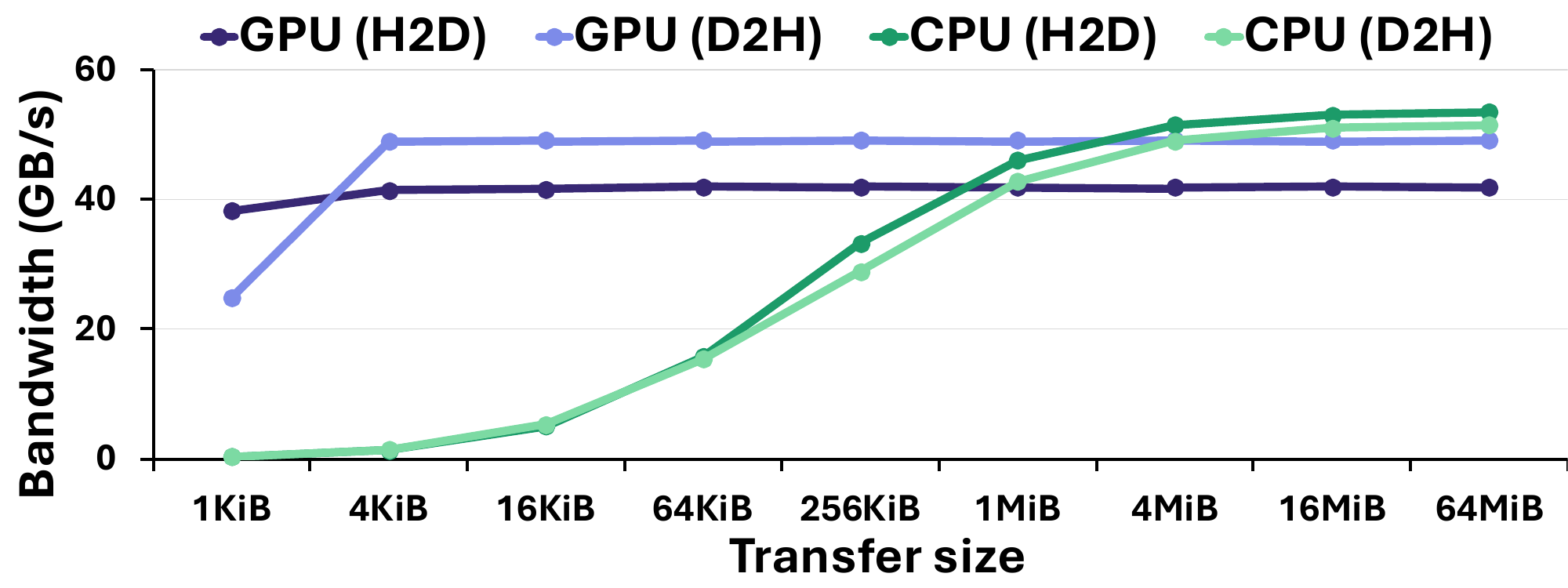}
    \caption{Comparison of CPU and GPU-initiated transfers.}
    \label{fig:bg:copy}
\end{figure}

\running{Modes of GPU-PCIe data transfers}
Applications typically move data across PCIe in two ways: fine-grained loads/stores (GPU-initiated) and bulk DMA (CPU-initiated).
\autoref{fig:bg:copy} shows the bandwidth for each when transferring from device to host (D2H) or vice-versa (H2D).
Similar results have been observed by others~\cite{vllm_host_offload}.

GPU-initiated transfers (\gic{}s) are preferred for small transfers used for graph workloads~\cite{Legion:ATC:2023, emogi:VLDB:2020} or embedding table lookups~\cite{dlrm:arxiv}, where GPU threads directly issue loads/stores to the target across the link.
Saturating the link depends on many GPU threads issuing parallel transfers.
The peak bandwidth attained does not match that of CPU-initiated due to smaller transactions and packet header overheads~\cite{emogi:VLDB:2020}.
Programmers typically reserve GPU SMs for transfers~\cite{Nanoflow:arxiv:2025, IBP:EuroSys:2026, Legion:ATC:2023}.

CPU-initiated transfers (\cic{}s) are preferred for larger copy sizes (>4MB).
\cic{} is done through the CUDA API, which uses DMA engines programmed to move the data.
Large transfers saturate the available bandwidth, while smaller transfers are bottlenecked by the overhead of programming the engine.

Large \cic{}s have high latency, so applications overlap them with compute.
CUDA provides \emph{async transfers} and \emph{streams}~\cite{cuda_stream} to minimize idle time and synchronization.
Async transfers allow the CPU to \textit{issue} a transfer without waiting for completion, returning control to the CPU immediately and letting the CPU and GPU work concurrently.
Each async transfer is issued to a specific stream --- a queue of commands guaranteed to execute in order.
Operations in separate streams have no guarantees, and can execute in parallel, allowing for one stream to perform compute and another independent transfers.
Streams themselves are opaque, and provide limited visibility into operations enqueued on them.

\subsection{GPU-PCIe Access Contention}
Increasingly, GPU operators recover utilization through co-location. 
Even for GPU-intensive workloads like ML training or inference, there is a growing line of work that identifies bubbles of low resource usage~\cite{harli:arxiv, deltaserve:arxiv, gpu_multi:arxiv, llm_coserve:NSDI:2026, bubbletea:arxiv}, and fills them with other tasks, like model fine-tuning. 
Bubble harvesting is feasible only if the parallel work does not greatly slow the primary task.
For PCIe, no mechanism guarantees this.

When multiple applications run concurrently on the same GPU, the PCIe link is shared between them, whether this is through MPS's spatial sharing~\cite{nvidia:mps} or MIG's~\cite{nvidia:mig} hardware-enforced compute isolation.
Neither provides configuration options for PCIe traffic.
Even systems with multiple GPUs connected through PCIe switches share PCIe bandwidth~\cite{Li:TPDS:2020}.

\begin{table}[t]
    \centering
    \footnotesize
    \caption{Performance of DLRM and GNN. DLRM alone does not fully use the GPU, but alongside GNN its latency spikes.}
    \label{tab:dlrm_legion_motiv}
    \begin{tabular}{|c|c|c|c|c|}
        \hline
        \multirow{2}{6em}{\textbf{Configuration}} & \multicolumn{2}{c|}{\textbf{DLRM}} & \textbf{Legion} & \textbf{SM active} \\
        & p50 (ms) & p99 (ms) & s/epoch & (\%)\\ \hline
        DLRM alone & 5.0 & 15.3 & - & 43\% \\ \hline
        Legion alone & - & - & 2.9 & 37\% \\ \hline
Co-located & 20.3 & \textbf{146.5} & 6.2 & 68\% \\ \hline
    \end{tabular}
\end{table}

To demonstrate PCIe interference, we ran a DLRM inference server~\cite{dlrm:arxiv} with a Criteo MLPerf dataset~\cite{dlrm_dcnv2}, at 90\% load (details in \autoref{subsec:eval:dlrm}). 
It had an average of only \rtodo{43\%} of SMs active, due to stragglers slowing down batches, seen in \autoref{tab:dlrm_legion_motiv}.
By co-locating a GNN training framework~\cite{Legion:ATC:2023} using MPS, the active SMs increased to \rtodo{68\%}, but PCIe interference increased DLRM's PCIe access latency, causing the p99 latency to spike to \rtodo{146.5}ms, violating a 60ms latency SLO~\cite{mlperfrules}.
Ideally, managing the PCIe link to prioritize the DLRM accesses could alleviate this, but these applications access PCIe data using fine-grained load/store operations by GPU threads, which currently cannot be arbitrated.

\subsection{Challenges in Arbitrating PCIe Transfers}\label{subsec:challenges}
The networking world has decades of research involving link sharing.
These straddle different objectives like congestion control~\cite{tpc_cc} or traffic scheduling~\cite{blink:MLSys:2020}.
The transport layer provides a point for traffic to be intercepted, allowing solutions to remain oblivious to the higher-layer usage.

Conversely, the async \cic{} API (e.g., cudaMemcpyAsync) provides ordering guarantees that heavily influence application design.
Abstracting out just the data transfer is difficult, as operation ordering can be violated (e.g., transfers execute before data is ready).
Any system that manages async \cic{} must guarantee it obeys the stream semantics without having complete information about the operations on the stream.

Crucially, GPU-initiated loads/stores to CPU memory are indistinguishable from HBM accesses at the ISA level.
To our knowledge, no existing work manages \gic{} accesses.
We borrow credit-based flow control and centralized arbitration from networking~\cite{homa:SIGCOMM:2018, fastpass:SIGCOMM:2014} for our system, but must identify unique interception points to manage PCIe traffic.

\section{\sys{} Design}\label{sec:design}

Arbitrating PCIe traffic requires either prioritizing some processes’ requests over others or dividing bandwidth among competing processes.
For example, a latency-sensitive DLRM server's accesses must have priority, to avoid suffering high latency.
Alternatively, link bandwidth should be shared for equal priority processes.
This must be done with minimal overhead and without reducing the PCIe bandwidth utilization. 
For \gic{} it must support high parallelism, while for \cic{} it must support asynchronous transfers.

\begin{figure}[t!]
     \centering
     \begin{subfigure}[b]{0.4\textwidth}
         \centering
         \includegraphics[width=\textwidth]{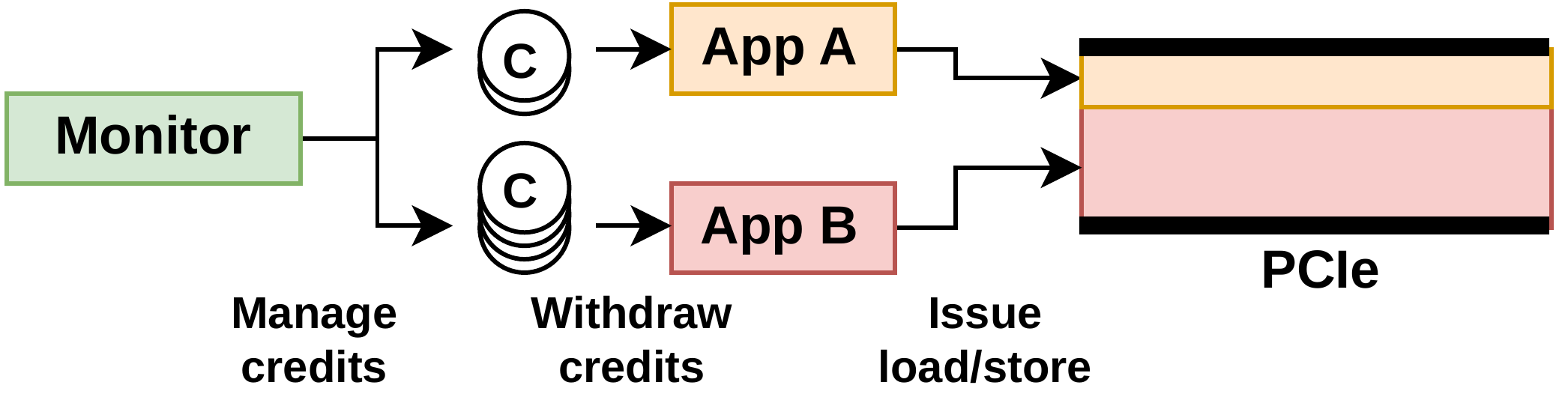}
         \caption{\sysgpu{}.}
         \label{fig:system:gpu}
     \end{subfigure}
     \hfill
     \begin{subfigure}[b]{0.4\textwidth}
         \centering
         \includegraphics[width=\textwidth]{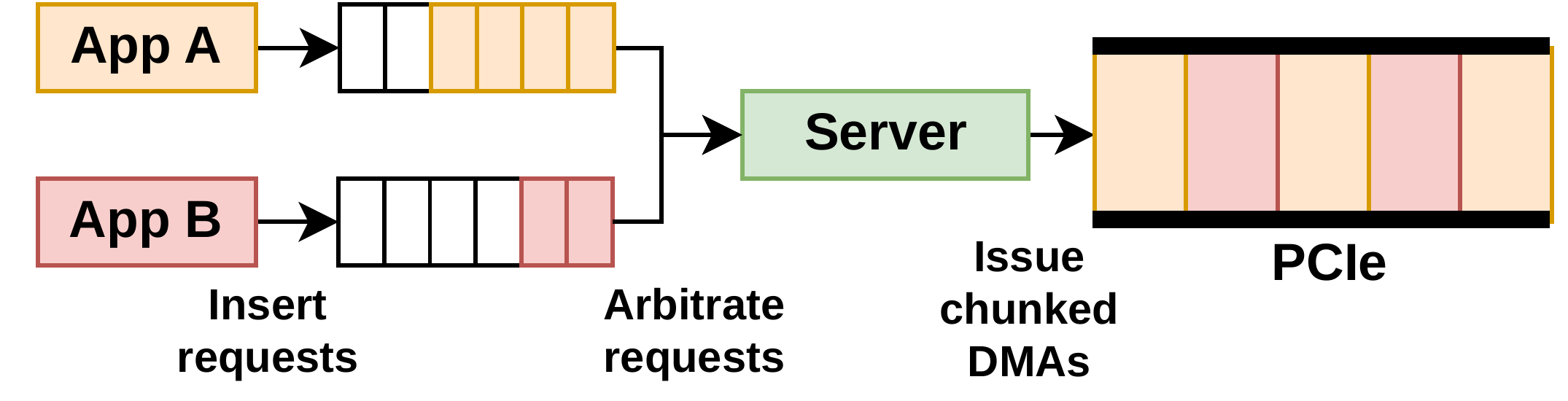}
         \caption{\syscpu{}.}
         \label{fig:system:cpu}
     \end{subfigure}
    \caption{Arbitrating link bandwidth through \sys{}.}
    \label{fig:system_new}
\end{figure}

We propose \syslong{} (\sys{}) --- consisting of \sysgpu{} and \syscpu{}, tailored to GPU- and CPU-initiated transfers respectively.
\sysgpu{} is a credit-based system which allows GPU threads to directly issue transfer operations (\autoref{fig:system:gpu}).
It uses lightweight monitor threads that reallocate credits to distribute the bandwidth.
\syscpu{} uses a centralized server process which manages all transfer operations (\autoref{fig:system:cpu}).
Each application is a client that passes its request to the server, which multiplexes the requests.
\syscpu{} ensures that client transfers adhere to the stream semantics guaranteed by existing CUDA API.

To use \sys{}, we provide an LLVM recompilation tool for \sysgpu{} that identifies GPU threads performing load/store accesses to CPU memory using taint tracking~\cite{taint_eraser:SOSR:2011, dynamic_taint:NDSS:2005}, and routes those accesses through our API.
For \syscpu{}, we provide an interposer library that reroutes \cic{} to our API without requiring code rewrite.
For peak performance, programmers can manually use our provided library, but it is not necessary to take advantage of the system.
We now discuss how \sysgpu{} and \syscpu{} function.

\subsection{\sysgpu{}}
\gic{}s are used for small transfer sizes.
We must support batches of transfers to sufficiently utilize the link bandwidth.

Having an intervening arbitrator is unsuitable, as communication between the application and arbitrator would require sending messages through a shared queue.
Insertion and removal from the queue involves atomic operations, making the queue a point of serialization, reducing parallelism and adding significant overhead.
Additionally, the arbitrator must reserve GPU SMs to perform the transfer, which applications typically already reserve, wasting resources.

\subsubsection{Credit-gated PCIe Access}

Network protocols in datacenters have a similar problem where they manage separated machines and their network bandwidth usage~\cite{homa:SIGCOMM:2018, fastpass:SIGCOMM:2014}.
We adapt these ideas to create a fast, dynamic system that manages the bandwidth of concurrent GPU applications issuing transfers.

For \gic{}, we use a credit-gated approach with a lightweight monitor that dynamically adjusts the credits of the concurrent applications.
Every application is initially given a large pool of credits, enough for each to saturate the PCIe bandwidth, with one credit corresponding to one byte of transferred data.
These credits are kept in GPU memory and shared with \sys{}'s process.
Before a GPU thread begins a transfer, it first decrements the credits.
When the credits hit 0, transfers must wait until the credits replenish.
The thread spins with an exponential backoff, starting at 100ns and doubling up to 32$\mu$s.
The credits thus provide flow control.
To handle both CPU to GPU transfers and vice-versa, two pools of credits are maintained, one for each direction.
As PCIe is a full-duplex link, each direction is independent.

The atomic operations used to reserve credits create contention for GPU threads, as atomic operations on a GPU memory location cause serialization.
To reduce this, each thread block keeps a small (4k) credit pool and a waiting count in its \textit{shared memory} (a user-managed partition of the L1 cache).
When a thread cannot obtain credits, it increments its block’s waiting count and waits, occasionally rechecking the block’s pool.
When a thread releases credits while another thread of its block is waiting, it adds them to the block’s pool instead of returning them to GPU memory.
The waiting thread then quickly gets the credits it needs without an extra round-trip to GPU memory, reducing atomic contention.
For a co-located GNN training workload, this resulted in 21\% faster training epochs without any impact on the other co-located application, due to reduced gating overhead when many threads were waiting on a limited credit window.

\subsubsection{Transparently Gating \gic{} with Taint Tracking} \label{subsec:design:taint_tracking}
Ideally, a process should be able to use \sysgpu{} without needing programmers to manually annotate every \gic{}.

Unfortunately, there are a few problems that make this non-trivial.
From the ISA perspective, \gic{}s are simple read/write operations identical to normal GPU memory accesses.
Consequently, there is no hook or special function that can be overloaded, unlike the CUDA library calls we interpose for \syscpu{}.
A program can have large amounts of GPU memory accesses interspersed with \gic{}s.
Gating them all adds excessive overhead as credits throttle bandwidth.

To resolve this, we use the principles of taint tracking from programming languages~\cite{taint_eraser:SOSR:2011, dynamic_taint:NDSS:2005} and repurpose them to discriminate between \gic{}s and regular GPU memory accesses, through static and dynamic analysis.
We provide both an LLVM compilation tool~\cite{llvm:cgo:2004} and a binary instrumentation tool~\cite{nvbit:Micro:2019} to perform this task.

At a high level, for every memory access instruction in the GPU code, we trace backwards the path of registers and instructions leading to the access, all the way up to a GPU kernel parameter.
If that parameter resides in GPU memory, we know the access needs no gate.
If the parameter is a pointer to CPU memory, we know it is \textit{tainted}, and so needs credit gating.
If the address is instead loaded from memory (e.g., a pointer to CPU memory stored in a GPU buffer), the path cannot be resolved to a parameter.

At runtime, each application maintains a bitmask tracking its entire address range at a 2MB (huge page) granularity.
Every time the program allocates GPU-accessible CPU memory through the CUDA API, we set the address range's bits in the mask.
For a 47-bit user space address range with a 2MB granularity, there are $2^{26}$ possible regions.
Tracking each with a bit costs only 8MB for the entire bitmask.
The bitmask is replicated in both CPU and GPU memory, and kept in sync.

We perform the taint tracking analysis on each GPU kernel to decide which accesses need gating.
When a kernel is launched, we check which parameters are in CPU memory and which are GPU.
We split memory accesses into three types: provably \gic{}, provably not \gic{}, and unknown.
When we see a provably not \gic{}, we make no modifications.
When an access derives from a parameter in CPU memory, it is provably \gic{}, and we gate it with credits before and after the access.
When the path cannot be resolved to a kernel parameter, we do conditional gating, where the GPU thread checks the bitmask to see if the address resolves to CPU memory, and only then does credit gating.
In this way, \sysgpu{} is applied to appropriate memory accesses without manual intervention.

We support this process through two tools.
The first is an LLVM recompilation tool that inserts the gates around memory accesses that may be \gic{} during a compile-time pass.
As parameter values are unknown at compile time, gates on parameter-derived accesses carry a condition the kernel evaluates when it starts --- if no parameter points to CPU memory, the gate is skipped.
This demonstrates how taint tracking is an effective method to transparently gate \gic{}.

We also developed a binary instrumentation tool built on NVBit~\cite{nvbit:Micro:2019}, that allows for gating without recompilation, helpful for closed-source binaries.
Taint tracking is done dynamically on the kernel binary at its first launch. 
At each launch, the CPU checks the parameters and runs either the gated or the original kernel.
Unfortunately, while taint tracking greatly reduces the overhead for transparent credit gating, binary instrumentation itself has significant overhead --- even for an oracle injecting empty functions, explored in \autoref{subsec:eval:credit_methods}.

\subsubsection{Credit Management}
We require dynamic management of credits as processes are joining and leaving.
32 \emph{monitor} GPU threads (a warp) are launched during \sys{}'s process start.
The monitor threads poll the credits of the applications around every 5$\mu$s.
When they notice a change in credits, they know that applications have started transferring data across PCIe.
When the credits return to default values, they know that transfers have stopped.
The threads communicate with each other, using cycle-latency warp intrinsics~\cite{cuda_warp_prim} to find out which applications are transferring. 
Then, based on the configured policy, the available credits of each application are adjusted appropriately.
This allows an isolated application to saturate the entire link, while dynamically splitting bandwidth for concurrent applications.

These threads must lie within the GPU so that credit management does not create PCIe accesses.
GPUs support hundreds of thousands of threads, so 32 is small, and we found it had negligible impact on application performance (\autoref{subsec:eval:credit_methods}).

\definecolor{vec}{RGB}{0, 0, 255}
\definecolor{ilpcolor}{RGB}{204, 0, 0}
\definecolor{blpcolor}{RGB}{255, 156, 0}

\begin{figure}
\begin{ccode}
@\textcolor{vec}{int4}@ reg_buffer[@\textcolor{blpcolor}{BLP\_FACTOR}@][@\textcolor{ilpcolor}{ILP\_FACTOR}@];
for (size_t j = 0; j < vecs @\textcolor{vec}{/ sizeof(int4)}@; j += stride) {
  // First issue all the independent reads
  @\textcolor{blpcolor}{for(int blp = 0; blp < BLP\_FACTOR; blp++)}@ {
    @\textcolor{ilpcolor}{for (int k = 0; k < ILP\_FACTOR; k++)}@ {
      reg_buffer[@\textcolor{blpcolor}{blp}@][@\textcolor{ilpcolor}{k}@] = 
        (@\textcolor{vec}{(int4**)}@src)[@\textcolor{blpcolor}{blp}@][@\textcolor{ilpcolor}{j + k * warpSize}@];
    }
  }
  // Now issue all the writes
  @\textcolor{blpcolor}{for(int blp = 0; blp < BLP\_FACTOR; blp++)}@ {
    @\textcolor{ilpcolor}{for (int k = 0; k < ILP\_FACTOR; k++)}@ {
      (@\textcolor{vec}{(int4**)}@dst)[@\textcolor{blpcolor}{blp}@][@\textcolor{ilpcolor}{j + k * warpSize}@] = 
        reg_buffer[@\textcolor{blpcolor}{blp}@][@\textcolor{ilpcolor}{k}@];
    }
  }
}
\end{ccode}
    \caption{Implementation of \textcolor{blue}{vectorization}, \textcolor{red}{ILP}, and \textcolor{orange}{BLP}.}
    \label{fig:code:copy}
\end{figure}

\begin{figure}
    \centering
    \includegraphics[width=\linewidth]{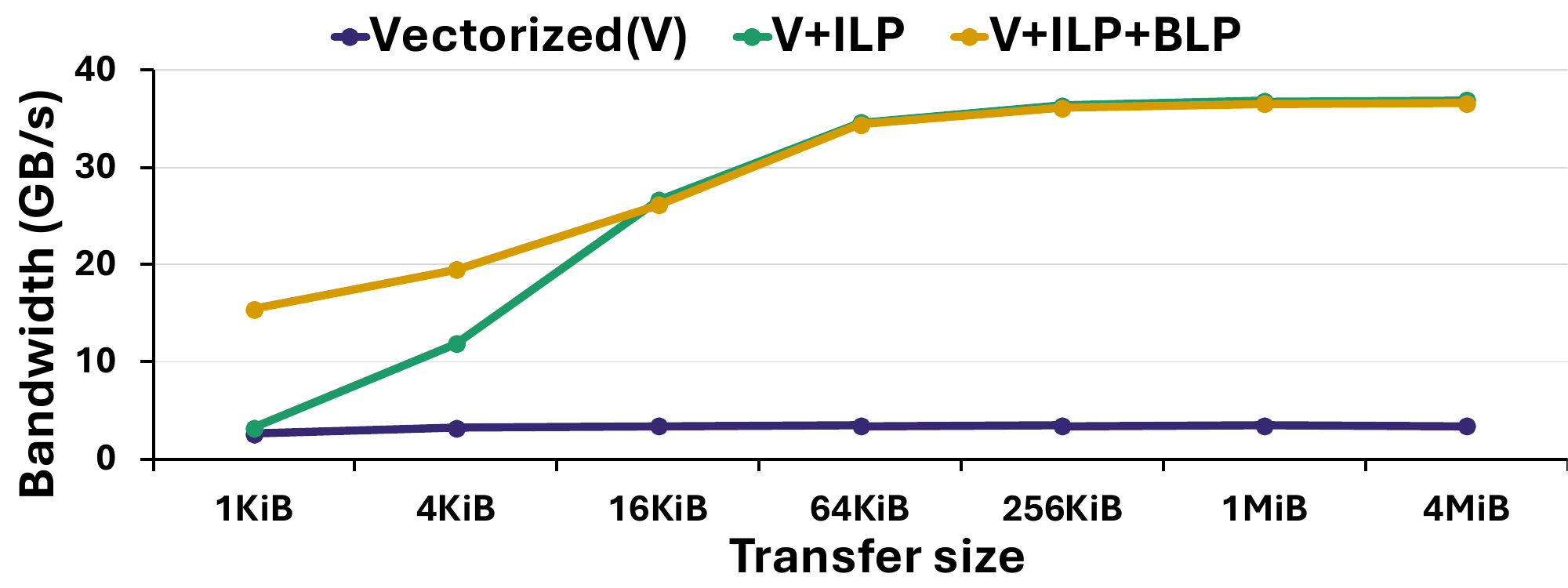}
    \caption{GPU-initiated transfer bandwidth with a single SM.}
    \label{fig:gpu_copying}
\end{figure}

\subsubsection{Maximizing Transfer Bandwidth}\label{subsec:design:gpu_copy}
While users can transparently opt in to \sysgpu{} through LLVM recompilation or binary instrumentation, we also provide a custom memcpy that integrates the credit gating with high-performance PCIe transfers.

Transferring data across PCIe requires careful optimization.
Prior work has shown how cache-alignment and cacheline-sized transfers improve PCIe bandwidth~\cite{emogi:VLDB:2020, IBP:EuroSys:2026}.
Another critical aspect is saturating the PCIe bandwidth with minimal SM usage.
For \gic{}, saturating bandwidth requires maximizing the number of in-flight memory requests.
Typically, transfers are performed by GPU threads reading data from a source buffer into a register, then writing the register to a destination.
Vector data types (e.g., CUDA's 16-byte int4) allow each thread to read/write more data per access, improving throughput.
However, we are limited by the number of transfer threads, which in turn is limited by the number of SMs used for transfers.

Rather than scaling up the number of transfer threads, we instead issue multiple independent memory requests per thread, shown in \autoref{fig:code:copy}.
To maintain many in-flight transfers, we allocate an array in GPU registers.
We exploit instruction-level parallelism (ILP) and buffer-level parallelism (BLP) to achieve large batches of in-flight transfers from fewer threads.

For ILP, each thread reads bytes from multiple source offsets for a single data transfer, seen in lines 5 and 6.
These reads carry no data dependency on one another and can be issued consecutively without waiting for prior reads to complete.
Once the register buffer is filled, we then write the values to the destination.
Reading and writing thus happens in independent intervals across a single source, creating batches of in-flight memory requests for each thread.
\autoref{fig:gpu_copying} shows how ILP allows the bandwidth to scale with the transfer size.

ILP relies on the source buffer being large enough to keep many reads in flight, but for smaller sizes (e.g., 1KiB) it does not provide improvement since there is not enough data per buffer.
BLP is useful in such scenarios --- rather than parallelizing only within a single source buffer, a thread batches multiple transfers (seen in lines 4 and 6)  reading both within and across source buffers in parallel.
\autoref{fig:gpu_copying} shows that BLP increases bandwidth utilization for smaller transfer sizes.

With these techniques, around 4--8 SMs (out of >100) are enough for peak bandwidth.
We also tested the H100 TMA engine~\cite{TMA}, which allows for GPU-initiated DMA transfers, but found that it only provided 40\% of the bandwidth of V + ILP + BLP for small transfers.

\subsection{\syscpu}
To handle transfers issued by the CPU, we create a separate server process that arbitrates the link. 
All processes that wish to use the link are clients, sending their requests to the server which decides the order in which to process them.

\subsubsection{Client-Server Communication}
Communication between the server and client is done through lock-free queues using POSIX shared memory.
Setting up the client involves three main steps: initialization, buffer registration, and transfer message passing.

\running{1) Initialization}
When the server process is launched, it creates an initialization buffer in shared memory.
Subsequent client applications allocate a shared transfer and command queue and inform the server using the initialization buffer.
The server then notes these queues and allocates address translation tables for the new client application.

\running{2) Buffer registration}
As the server is a separate process, it does not have access to client memory ranges.
Buffer registration is needed so that the server can issue transfers to client memory on their behalf.
For each GPU memory buffer the client wishes to register, it retrieves the cudaIpcMemHandle and sends it to the server through the command queue, along with the buffer's virtual address.
The cudaIpcMemHandle is a structure that allows the server to map the same physical GPU memory range to its own address space.
The server notes the client's virtual address and its own virtual address for the buffer in the translation table.
CPU memory buffers follow a similar process, using POSIX shared memory.

\running{3) Transfer message passing}
The client sends transfer requests to the server using its shared transfer queue, providing the virtual addresses of the source and destination.
The server uses the translation tables to convert the client virtual addresses to the server virtual addresses, then issues the transfer when appropriate (\autoref{subsec:design:policy}).
As PCIe is a full-duplex link, separate queues are maintained for transfers from CPU to GPU and vice-versa.
The server uses two threads, each managing one traffic direction, allowing the two to overlap.

\running{\syscpu{} API}
Every \sys{} API call has an exact CUDA analogue, making integration straightforward.
We provide an interposer library that automatically reroutes the relevant CUDA calls to our custom API through the LD\_PRELOAD environment variable, removing the need to rewrite the application.
The first time any of these APIs are called by the client, it performs the initialization steps to create the shared transfer and command queues. This is then reused across operations.

\subsubsection{Server Design}\label{sec:design:cpu:server}

The server must guarantee correctness by maintaining semantics of CUDA operations, while ensuring high performance.

CUDA provides synchronous (sync) and asynchronous (async) \cic{}.
Sync transfers are simple to handle.
The client sends a message to the server and waits while the server does the transfer.
On receiving a completion response from the server, the client does further operations.

Async transfers have significant hurdles.
They are handled through CUDA \textit{streams}~\cite{cuda_stream}, which are queues of operations opaquely handled by the GPU driver. 
They provide minimal information about the operations present in the stream.
The CPU can fire and forget an async transfer (i.e., \emph{issue} the operation), while the relative ordering of the transfer with other operations on the same CUDA stream is guaranteed by the runtime.
However, we cannot find out the operations queued before the transfer or how many are queued after.

For correctness and performance, \syscpu{} must provide the same guarantees and properties.
This creates a set of different objectives, satisfying all of which can be difficult.
We explore execution styles to balance these requirements, discussing failing techniques before laying out our final design.

\noindent\textbf{Correctness (C)}:
\begin{enumerate}
    \item A CiT must start only after all previous operations in the stream have completed.
    \item Operations issued after the transfer must only execute after the transfer completes.
\end{enumerate}

\noindent\textbf{Performance (P)}:
\begin{enumerate}
    \item Issuing async CiT should not block the client's CPU.
    \item The link should remain minimally idle --- if a transfer can get executed, it should use the link.
    \item A high-priority request (HPR) should take precedence over a lower priority request (LPR) at all times, i.e., LPRs should not block an HPR for a significant time.
\end{enumerate}

\begin{figure*}[ht]
    \centering
     \begin{subfigure}[b]{0.25\textwidth}
         \centering
         \includegraphics[width=\textwidth]{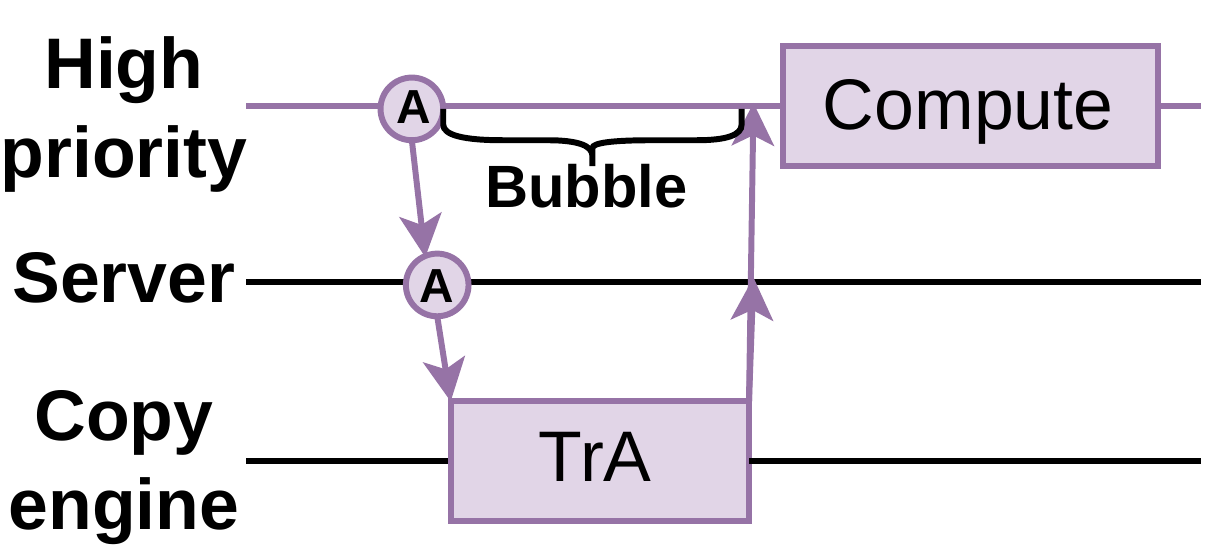}
         \caption{Sync execution.}
         \label{fig:timing:naive}
     \end{subfigure}
     \hfill
     \begin{subfigure}[b]{0.3\textwidth}
         \centering
         \includegraphics[width=\textwidth]{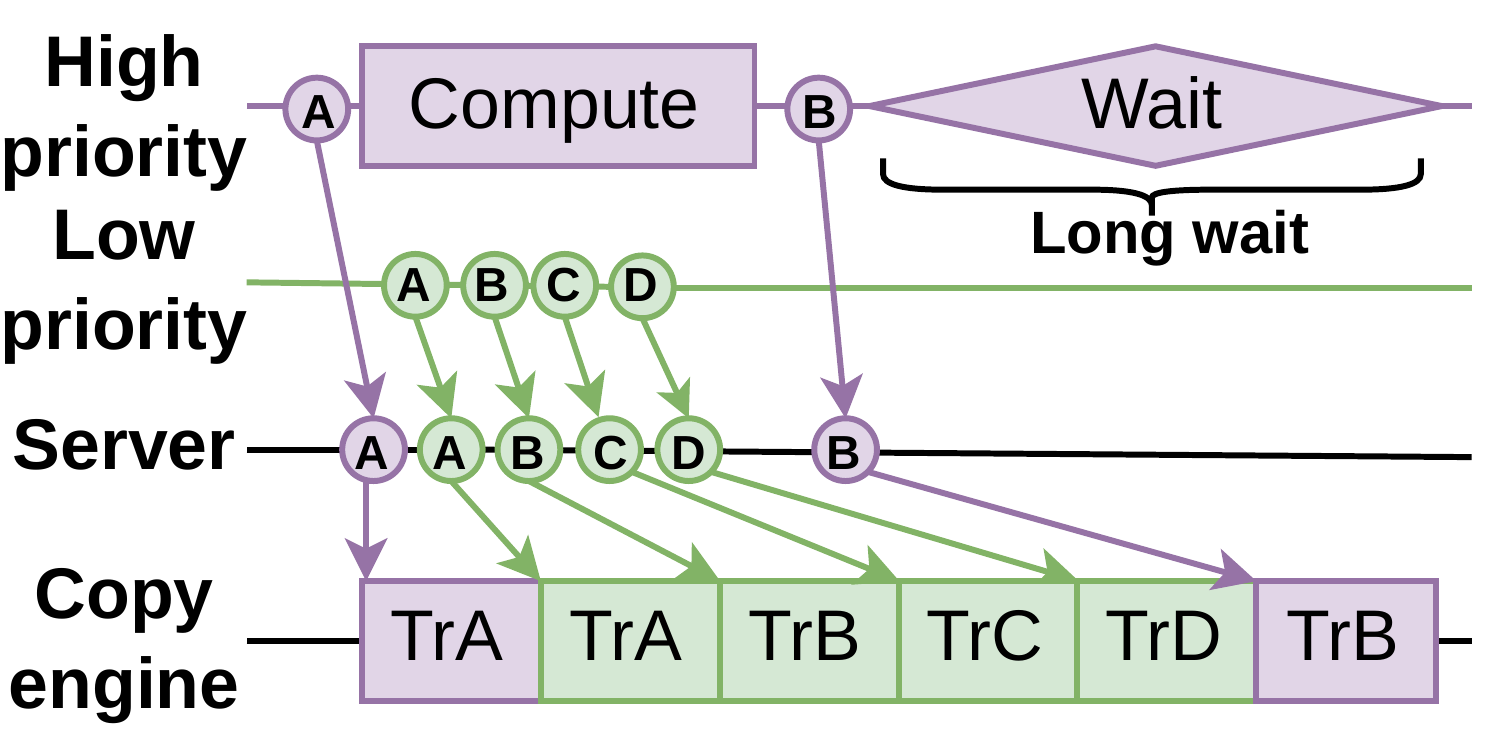}
         \caption{LPR delaying HPR transfer.}
         \label{fig:timing:current}
     \end{subfigure}
     \hfill
     \begin{subfigure}[b]{0.3\textwidth}
         \centering
         \includegraphics[width=\textwidth]{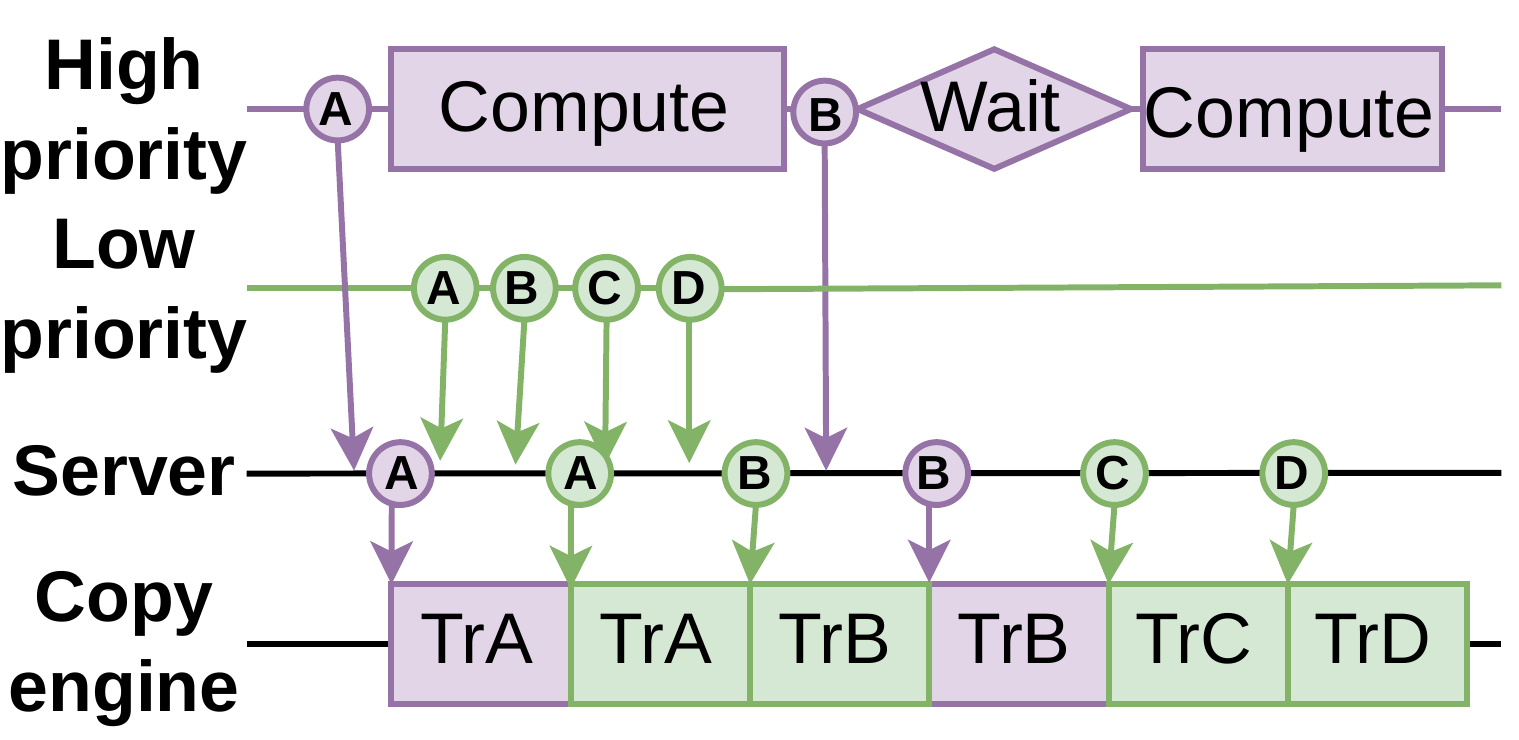}
         \caption{\sys{} execution.}
         \label{fig:timing:system}
     \end{subfigure}
    \caption{Timeline of operations. Circles indicate CPU issuing transfers, while labeled rectangles are the execution.}
    \label{fig:timing}
\end{figure*}

The simplest way to meet the correctness requirements is to treat all transfers as synchronous. 
The client waits for the stream to empty, issues the transfer to the server, then waits for it to complete.
However, this violates P1 and causes execution bubbles, shown in \autoref{fig:timing:naive}.
We need a way to send a transfer request to the server without waiting for completion.

We can use CUDA Events~\cite{cuda_stream} to signal when a transfer is allowed to execute.
CUDA Events provide an API that allows a marker to be placed in a stream.
They can be queried to check whether all previous operations in the stream have completed, can be transferred across processes, and can force a stream to wait for prior operations from another stream.

The client creates an Event, marks the current stream, then sends it to the server with the transfer operation details.
The server queries the Event to see whether it can execute the transfer (C1).
It then issues the async transfer, and sends an Event in response.
The client then stores the Event in the stream to ensure that further operations wait for the Event to complete first (C2).
Neither the server nor client execute blocking operations (P1).

However, when we come to (P2) and (P3), several issues arise.
As the transfers server-side are async, a low priority client can issue many async transfers while the other client is busy.
The server then executes all of these, hogging the link for a significant time, violating (P3), seen in \autoref{fig:timing:current}. 
We can force the LPRs to wait, and see whether an HPR comes up, but this wait is unbounded and violates (P2).

An option is to delay the server in between issuing each async transfer, so that a burst of async transfers are not issued at once. 
However, the server can only hand the client back an Event once it has issued the transfer.
Clients must wait until the transfer is issued by the server before they can issue more operations in the stream, so any delays in issuing are directly reflected to clients.
This starts resembling the server doing sync transfers, once again violating (P1).

To resolve the previously discussed limitations, we split the process of server-directed transfers into three parts.
(1) Indicate whether prior client work has completed, (2) issue the transfer command server-side and (3) indicate that the transfer has completed.
For (1), the client generates an Event, places it in the stream, sends it to the server alongside the transfer operation. 
The server queries the Event to know whether it can issue the transfer.
When the transfer is ready, the server performs the transfer \emph{synchronously}.

The client meanwhile issues a \textit{cuStreamWaitValue} call, which tells the stream to wait until a variable is a certain value or higher.
We use the head of the transfer queue as the variable, a monotonically increasing number, and set the value to be the current queue slot + 1.
This pauses the stream until the server executes our transfer and moves the queue head.
Here, we see (C1) and (C2) are satisfied, by the Event and wait function respectively.
None of these operations block, satisfying (P1).
The server is synchronous, and always issues a transfer when the link is idle, satisfying (P2), shown in \autoref{fig:timing:system}.

For (P3), we observed that when the server finishes a transfer and updates the head variable, there can be a slight delay before the client's stream registers the transfer is complete.
If the client issued two transfers in a row and the server completes the first, it may still see the second transfer's Event is not ready, causing the server to issue an LPR.
To avoid this, when the server completes an HPR and sees another pending, it does a small wait (5$\mu$s) to check if the HPR becomes ready.

Furthermore, we use chunking to prevent a single, large LPR from significantly occupying the link.
Every transfer is broken into chunks by the server.
Normal requests use \rtodo{64MB}, while low priority requests are broken into \rtodo{8MB} chunks --- bounding delay to \rtodo{0.15ms} for our link.
We empirically validate these choices in \autoref{subsec:eval:chunking}.
The server transfers a chunk at a time, and the client receives a completion response after all the chunks in its request have finished.
This ensures that an HPR is delayed by at most the time required for a small chunk and not the full request, which may be significantly larger.

\subsection{GPU-PCIe Arbitration Policies}\label{subsec:design:policy}
The policies we use to arbitrate the bandwidth of concurrent applications are decoupled from the previously described enforcement mechanisms.

To show the flexibility of these mechanisms, we discuss three policies that \sys{} natively supports: Priority, Weighted, and Equal.
The policy is passed to the server process as a command-line argument when it starts, and each client specifies its priority or weight through an environment variable.

\running{Priority}
Applications are divided into priority classes. Lower priority applications may use the link when idle, while higher priority applications should experience minimal delays.

\sysgpu{} supports this policy by having the monitor poll the credits of all applications.
When a high-priority process begins transferring (after decrementing its credits) the monitor responds by setting the credits of all lower priority processes to 0.
Once the high-priority process's credits are restored to full, the monitor knows that it has finished transferring, and restores the credits of the lower priority processes.

For \syscpu{}, the server polls all pending requests, and when it sees an HPR it schedules the request immediately.
When an LPR arrives, it checks if any HPRs are pending, and schedules it only if the link is idle.
LPRs use a smaller chunk size so that HPRs do not wait too long.

\running{Weighted}
Applications are given weights, with the expectation that the link bandwidth is divided in weight ratio.

\sysgpu{} identifies the applications sending data by checking whose credits have reduced.
Among these applications, it reallocates the credits to match the ratio of weights, i.e., if an application has twice the weight of another, it is given twice the credits.
This divides the bandwidth in a weighted manner among transferring applications.

\syscpu{} tracks the amount of data transferred by each application as it executes their requested transfers.
It then prioritizes applications by trying to match the ratio of the weights to the ratio of transferred data.
If multiple applications send requests to the server, it chooses the one whose ratio of sent data to weight is minimal.
The tracked amount of data transferred is reset at 200ms intervals to arbitrate bandwidth based on recent trends and avoid punishing an application for a large burst of transfers issued a long time ago.

\running{Equal} This is a special case of the Weighted policy when all application weights are set to 1. The system behaves as such.

\subsection{Cross-domain Traffic}
\sysgpu{} and \syscpu{} manage GPU-initiated and CPU-initiated transfers respectively, but each divides PCIe bandwidth without awareness of the other. 
\sys{} must arbitrate traffic across domains as well.

Each component runs at exactly the side that issues the transfers, which is what makes them effective and low overhead, but this also places the two on opposite sides of the PCIe link. 
Coordinating on every transfer is impractical --- \gic{} accesses are bytes
to kilobytes, and a PCIe round trip for coordination before every access would double its latency and consume bandwidth itself.
Conversely, making either side wait for the other would leave the link idle.

We therefore let the two sides transfer concurrently and update each other's view lazily, allowing short-term drift from the policy split while dividing bandwidth correctly long term. 

The two share a cross-domain table kept in CPU memory. 
\syscpu{} reads the table and updates its portion before every DMA, writing the process it is currently transferring for, and its policy usage.
Then it checks the GPU portion.
Since a transfer cannot be preempted once issued, it uses small chunks when a \gic{} is active, reducing how long the two sides overlap.

\sysgpu{} publishes each process's transferred bytes in 1MB steps, bounding how far the table lags transfers while keeping updates infrequent.
It indicates whether a process is using credits, and reads the CPU portion about every hundred microseconds, updating a local copy it maintains.

Under priority, if a higher-priority \gic{} process is active in the same direction, \syscpu{} waits before issuing its next chunk.
Similarly, \sysgpu{} withdraws the credits of any \gic{} process that \syscpu{}'s current transfer outranks.
Under equal and weighted sharing, neither side stops: \syscpu{} paces its transfers to its weighted share of the bandwidth measured from the GPU portion, and \sysgpu{} shrinks a \gic{} process's credit window when the CPU-side process holds the larger weight, so the link stays fully used when either side has no demand.
We see in~\autoref{subsec:eval:cross_domain} that this lazy communication is sufficient to enforce the requested policy.

\subsection{Applicability and Limitations}\label{subsec:applicability}
\sys{} targets operators co-locating their own workloads to raise GPU utilization, currently a problem at scale~\cite{AntMan:OSDI:2020, lithos:sosp:2025}.
It assumes every co-located application is routed through \sys{} and cooperates. 
Applications that bypass \sys{} use the link unarbitrated, and \sys{} provides no protection against malicious tenants.
The server maps clients' registered buffers, so all clients must share a trust domain.

\sys{} arbitrates memory accesses across PCIe for a single GPU.
Other sources of PCIe use, such as GPUDirect RDMA/Storage~\cite{GPUDirectStorage}, are also started by the CPU or GPU, where \sys{} could arbitrate them.
We leave these, multi-GPU contention behind a PCIe switch, and failure handling (e.g., reclaiming credits after crash) as future work.

\section{Evaluation} \label{sec:eval}

Our evaluation answers the following questions:
\begin{enumerate}
    \item How does \sys{} manage PCIe contention for real-world applications like DLRM inference, GNN training, and offloaded LLM inference? (\autoref{subsec:eval:app})
    \item How well does \sys{} arbitrate the bandwidth among concurrently copying processes and does it match the expectations of policies? (\autoref{subsec:eval:micro})
    \item How do \sys{}'s design aspects impact performance? (\autoref{subsec:eval:design_ablation})
\end{enumerate}

\running{System configuration}
We run our experiments on a machine with an H100 SXM GPU with PCIe 5.0 x16 as the CPU-GPU interconnect. 
This provides a theoretical bandwidth limit of 64GB/s per direction. 
In practice, we observe up to $\sim57$ GB/s.
Our CPU is AMD EPYC 9554 (2 sockets, 64 cores each) with 1.5 TB DRAM. We bind each run to the GPU’s NUMA node.
Our system is built with CUDA 12.8 and NVIDIA driver 590.48.01. The PyTorch-based workloads use PyTorch 2.13 with CUDA 13.0 due to versioning issues.
Co-located runs use MPS~\cite{nvidia:mps}, which spatially shares the GPU among processes.

\running{AI disclosure}
The authors designed \sys{} and coded an initial prototype of \syscpu{} and \sysgpu{}.
Further implementation details, including the LLVM instrumentation pass, as well as experiment scripts and runs, were performed by an AI coding agent under the authors' directions.
The authors specified experiments and reviewed changes.
The design (\autoref{sec:design}) and insights drawn from evaluation (\autoref{sec:eval}) are the authors’ own.

\subsection{Application Performance} \label{subsec:eval:app}
We evaluate \sys{}'s usefulness across three applications: DLRM serving, GNN training, and offline LLM inference.
We take the average performance across three runs.
We now describe the frameworks and configurations we used.

\running{DLRM inference}
We use MLPerf’s pre-trained DLRM-DCNv2 checkpoint~\cite{dlrm_dcnv2} with FBGEMM's FP16 embedding tables using host-mapped lookups~\cite{fbgemm}. 
This keeps the large DLRM embedding tables in CPU memory, a commonly employed technique~\cite{ugache:SOSP:2023}.
For each batch of requests it looks up these embedding tables using \gic{} to convert sparse features into dense embeddings. It then does the required compute on the fully constructed tensors.

We run a subset of day 23 of MLPerf's preprocessed dataset~\cite{dlrm_dcnv2} imitating MLPerf Server's Poisson arrival rate of 100--700 samples per query. We send 650 queries per second which keeps the DLRM server heavily loaded at 90\% --- the fraction of time the server spends processing a batch of requests.
Queued queries are batched together, up to 2048 samples.
We use our LLVM recompilation tool to credit-gate DLRM with \sys{} without requiring manual code rewrites.

\running{GNN training}
For GNN training, we use Legion~\cite{Legion:ATC:2023}, which keeps graph data in CPU memory, like topology and feature vectors of graph nodes.
It uses separate processes for sampling and training.
The sampling process constructs dense feature vector mini-batches by performing a breadth-first search on the graph, fetching data using \gic{}.
The trainer performs the training compute in parallel.
We run Legion without its feature cache so both the graph and feature vectors are in CPU memory.
We train the GraphSAGE model~\cite{graphsage} on MAG240M~\cite{ogb:neurips:2020, hu2021ogblsc}, a $\sim$190GB dataset, with a batch size of 8000, similar to prior work~\cite{Legion:ATC:2023}.
We use our LLVM recompilation tool for credit-gating without manual code rewrite.

\running{Offline LLM inference}
We also evaluate \sys{}'s effectiveness with FlexGen~\cite{FlexGen:ICML:2023}, an LLM offloading system that keeps the generated key-value (KV) cache of ongoing requests in larger CPU memory.
While compute is ongoing for the current layer, it uses \cic{} to move the KV cache for the next LLM layer into GPU memory, overlapping the two operations.
We run OPT-1.3B~\cite{optmodel}, with batch size 32, 1920-token prompts, and 32 generated tokens, imitating prior work~\cite{infinigen:osdi:2024}.

\begin{table}[t]
    \centering
    \footnotesize
    \caption{Latency-sensitive DLRM co-located with GNN training.}
    \label{tab:dlrm_legion}
    \begin{tabular}{|c|c|c|c|c|}\hline
        \multirow{2}{6em}{\textbf{Configuration}} & \multicolumn{2}{c|}{\textbf{DLRM}} & \textbf{Legion} & \textbf{SM active} \\
        & p50 (ms) & p99 (ms) & s/epoch & (\%)\\ \hline
Co-located & 20.3 & \textbf{146.5} & 6.2 & 68\% \\ \hline
\makecell{Co-located + \sys{} \\(DLRM Priority)} & 10.9 & 38.2 & 6.5 & 80\% \\ \hline
    \end{tabular}
\end{table}

\subsubsection{Co-locating DLRM Inference and GNN Training}\label{subsec:eval:dlrm}
We evaluate the effect of co-locating DLRM inference with GNN training.
DLRMs are latency-sensitive inference workloads used for tasks like ad recommendation.
Their evaluation metrics are 50th percentile (p50) and 99th percentile (p99) request latencies.
A p99 latency above 60ms is considered an SLO violation~\cite{mlperfrules}, and becomes the upper-bound target for inference.
We found that DLRM did not saturate the GPU resources, keeping only \rtodo{43\%} of SMs active on average.
This low utilization stems from a few stragglers causing long tails.

This makes DLRM an effective co-location target with a lower priority process that could absorb the underutilized GPU resources.
We run GNN training as the low priority task --- training iterations proceed in the background improving GPU utilization, while DLRM inference is the primary task.

\autoref{tab:dlrm_legion_motiv} shows their isolated performance, while \autoref{tab:dlrm_legion} shows DLRM's p50 and p99 latencies for co-located requests, alongside Legion's time per training epoch.
When co-located, we see DLRM latency shoot up greatly, exceeding the 60ms target for the p99 latency --- a severe SLO violation.
Legion's frequent PCIe accesses hinder DLRM's latency-sensitive accesses, increasing time spent waiting for data to arrive.

By applying \sys{}, we are able to protect DLRM's accesses, ensuring that the latencies do not exceed the SLO.
This brings DLRM's latencies back to within acceptable ranges, with just \rtodo{5\%} slower training epochs for Legion.
This shows that \sys{} is an effective mechanism for managing PCIe interference between a critical and background application.

We also tried MPS's static SM partitioning, which splits SMs across processes.
A 12:3 SM split\footnote{Static SM partitioning by MPS for our driver left 12 SMs unused.} across DLRM:Legion met the SLO (p99 of 47.4 ms), but slowed Legion by 25\% versus \sys{} (8.1 vs 6.5 s/epoch).
This is because Legion's lower SM count throttled the number of PCIe accesses it could make, improving DLRM latencies, but also lowered Legion's performance greatly.
Increasing Legion's SMs further caused DLRM to cross the SLO again.

\begin{figure}[ht]
    \centering
     \begin{subfigure}[b]{0.45\textwidth}
         \centering
        \includegraphics[width=\linewidth]{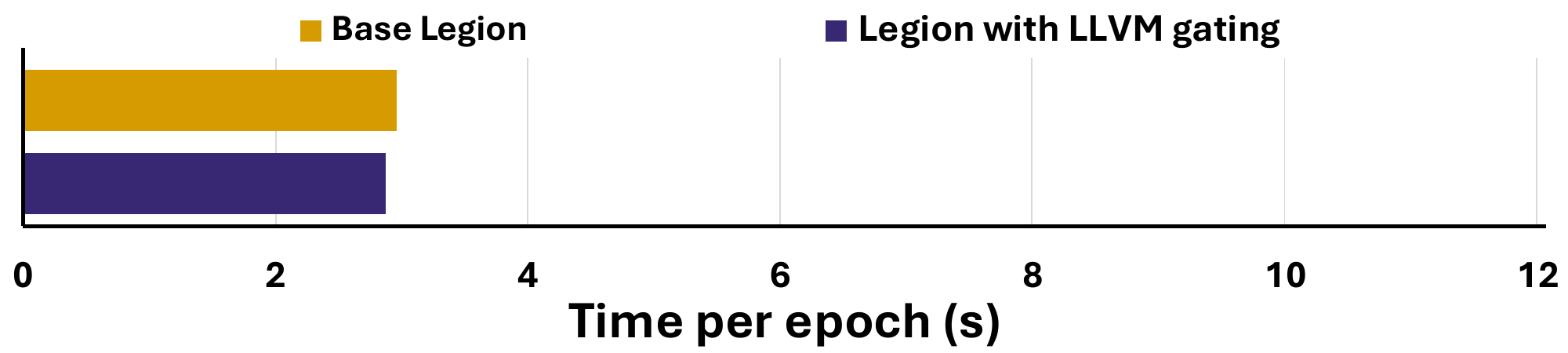}
         \caption{Legion isolated.}
         \label{fig:eval:legion_isolated}
     \end{subfigure}
     \begin{subfigure}[b]{0.45\textwidth}
         \centering
        \includegraphics[width=\linewidth]{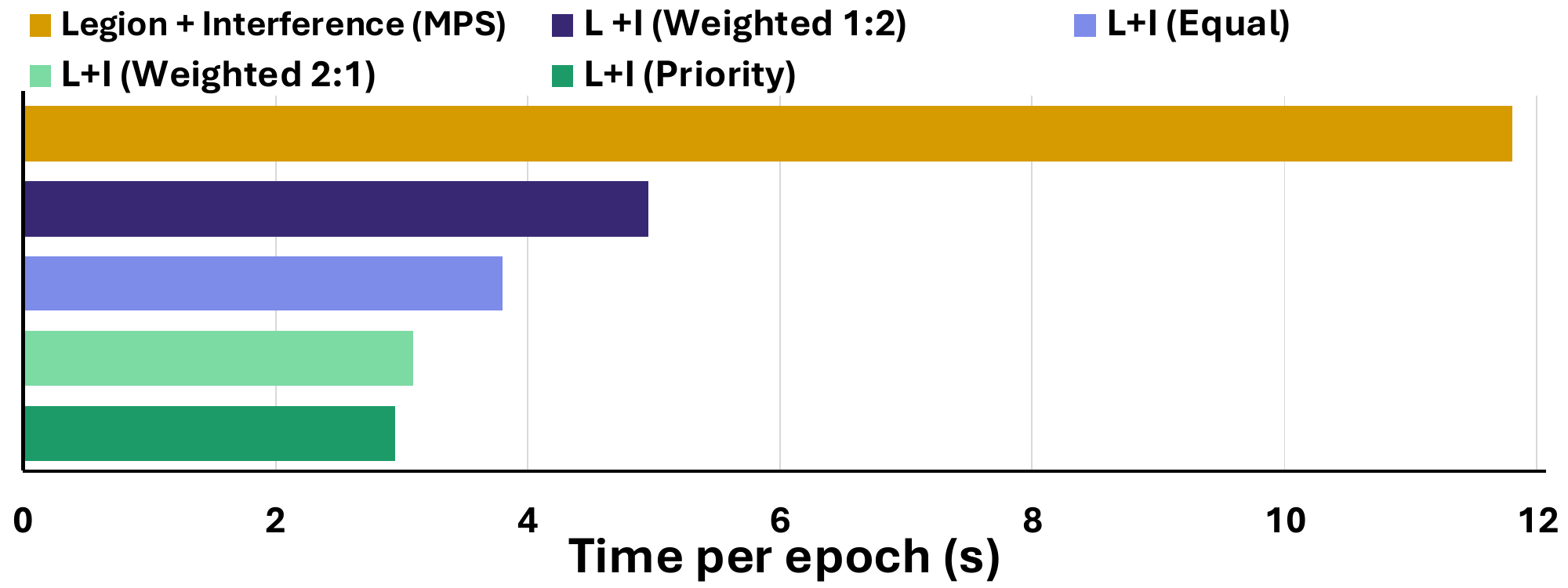}
         \caption{Legion co-located with interfering process.}
         \label{fig:eval:legion_colocated}
     \end{subfigure}
    \caption{Performance of Legion with different strategies.}
    \label{fig:eval:legion}
\end{figure}
\vspace{-1em}

\subsubsection{Graph Neural Network (GNN) Training}\label{subsec:eval:legion}
We evaluate Legion~\cite{Legion:ATC:2023}, a GNN training framework, co-located with an interfering process that continuously issues \gic{}.
The main evaluation metric is the time per training epoch. 
Legion moves data across the PCIe during its execution (overlapped with compute), but its distributed and kilobyte-sized transfers make it use 40\% of available bandwidth.

In \autoref{fig:eval:legion}, we plot the average latency per training epoch across fifteen epochs (lower is better), excluding the first epoch which has extra one-time setup costs like memory allocation overheads.
Comparing baseline Legion with one running through \sysgpu{} in \autoref{fig:eval:legion_isolated}, we see that the credit-gated system adds negligible overhead.

When Legion is co-located, its epoch latency increases to \rtodo{$4\times$} the baseline.
This is because Legion's PCIe accesses end up contending with the co-located process, increasing Legion's access latencies.
By simply giving Legion a 1:2 bandwidth ratio, we are able to bring the overhead down to \rtodo{68\%}, as it now has dedicated bandwidth to complete its accesses.
When Legion has high priority, its latency is within \rtodo{$1\%$} of isolated performance, essentially removing contention.

\begin{figure}[t]
    \centering
     \begin{subfigure}[b]{0.45\textwidth}
         \centering
        \includegraphics[width=\linewidth]{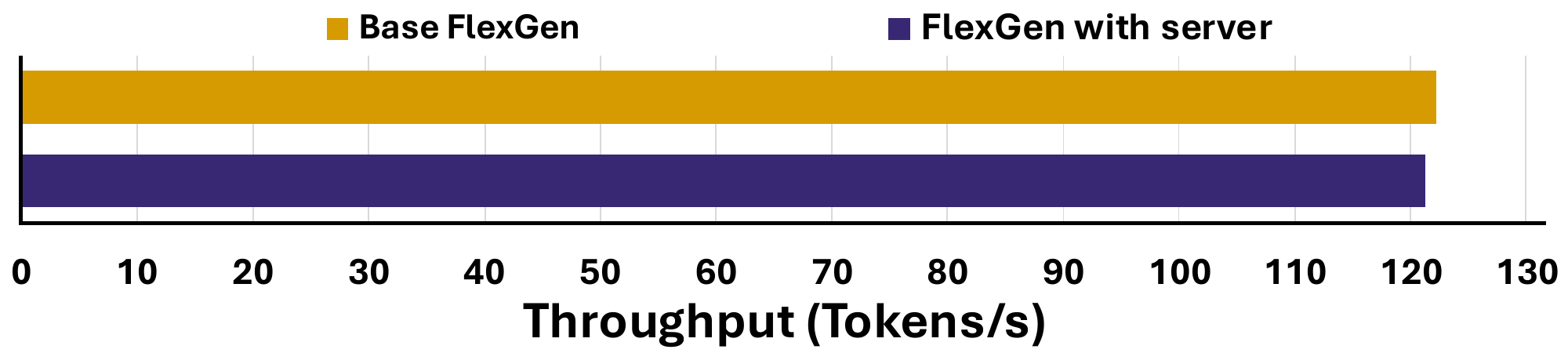}
         \caption{FlexGen isolated.}
         \label{fig:eval:flexgen_isolated}
     \end{subfigure}
     \begin{subfigure}[b]{0.45\textwidth}
         \centering
        \includegraphics[width=\linewidth]{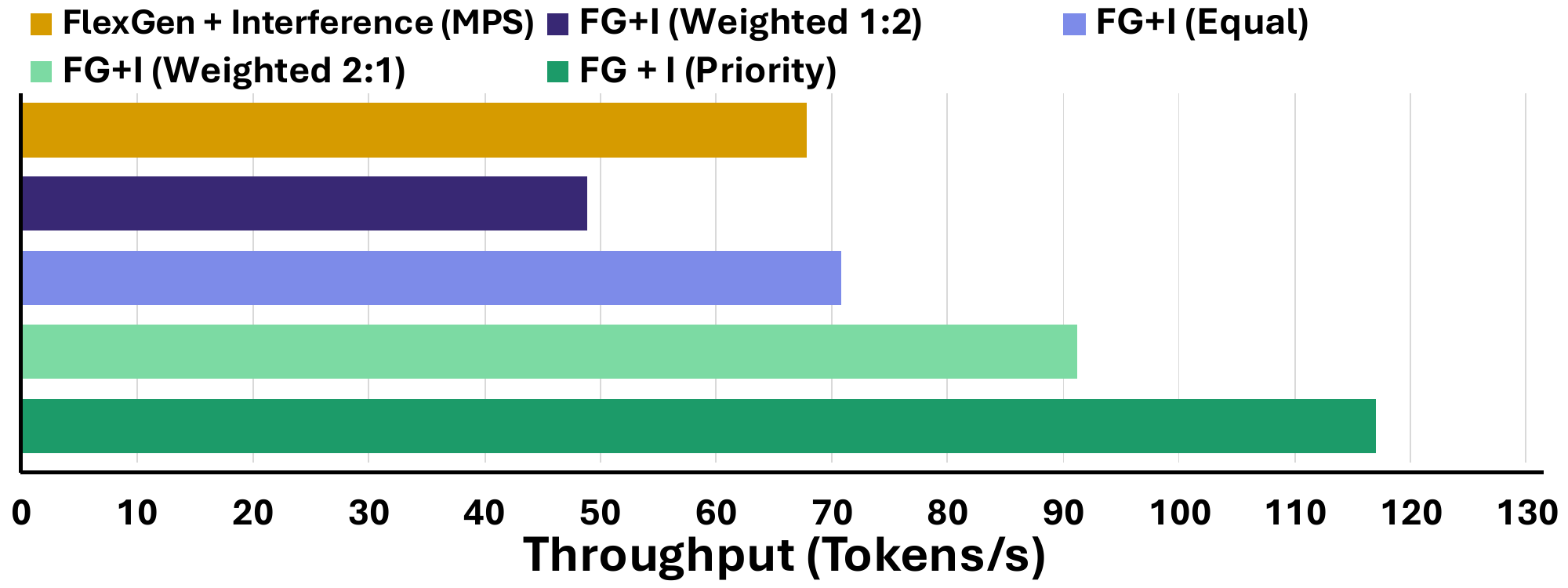}
         \caption{FlexGen co-located with interfering process.}
         \label{fig:eval:flexgen_colocated}
     \end{subfigure}
    \caption{Performance of FlexGen with different strategies.}
    \label{fig:eval:flexgen}
\end{figure}

\subsubsection{Offline Large Language Model (LLM) Inference}\label{subsec:eval:flexgen}
We also evaluate \sys{}'s effectiveness with FlexGen~\cite{FlexGen:ICML:2023}, an LLM offloading framework.
This type of system is typically used for offline inference, where throughput is the main evaluation metric.
We found FlexGen uses 80--90\% of available PCIe bandwidth during decode, making it PCIe-intensive.

In \autoref{fig:eval:flexgen} we see FlexGen's (FG) throughput across different scenarios (higher is better).
We first run isolated FG, without and with \syscpu{}, to see the peak isolated performance of FG (\autoref{fig:eval:flexgen_isolated}).
The first bar shows the throughput FlexGen obtains when run alone --- the peak throughput achievable.
The second bar does the same, but all PCIe requests are handled by \syscpu{}'s server.
We observe the performance remains steady, and that the server adds negligible overhead ($< 1\%$).

We then run a process in parallel which is constantly interfering by sending 1GB copies across the PCIe (\autoref{fig:eval:flexgen_colocated}). 
The first bar shows the performance of FlexGen when an interfering application is run in parallel without \sys{}.
Here, we set FlexGen's priority to highest in NVIDIA MPS, causing FlexGen's kernel launches to have priority over compute units.
As the PCIe is the point of contention, this has a negligible effect, with FlexGen's throughput dropping to \rtodo{55\%}.
We must arbitrate the PCIe link, not the compute units.

With \syscpu{}, we can apply a desired arbitration policy to adjust the allocation of PCIe across applications, demonstrated by the final 4 bars.
If desired, we can give FlexGen less or more weight, dividing the PCIe bandwidth with the interfering application.
We also have the option to mark FlexGen as high priority, causing its requests to be served as soon as possible.
Here, FlexGen reaches \rtodo{95\%} peak throughput despite being co-located with an interfering application.

\subsection{\sys{} Bandwidth Arbitration}\label{subsec:eval:micro}
In this subsection, we analyze the bandwidth arbitration capabilities of \sys{} using microbenchmarks.

We devise two microbenchmarks to stress test our system: one for GPU-initiated and one for CPU-initiated.
The \gic{} microbenchmark launches a GPU kernel that continuously moves data from the GPU memory to CPU memory or vice-versa.
The \cic{} runs cudaMemcpy operations (CPU-initiated DMA) in a tight loop, continuously using the PCIe.

\begin{figure}[ht]
    \centering
     \includegraphics[width=0.45\textwidth]{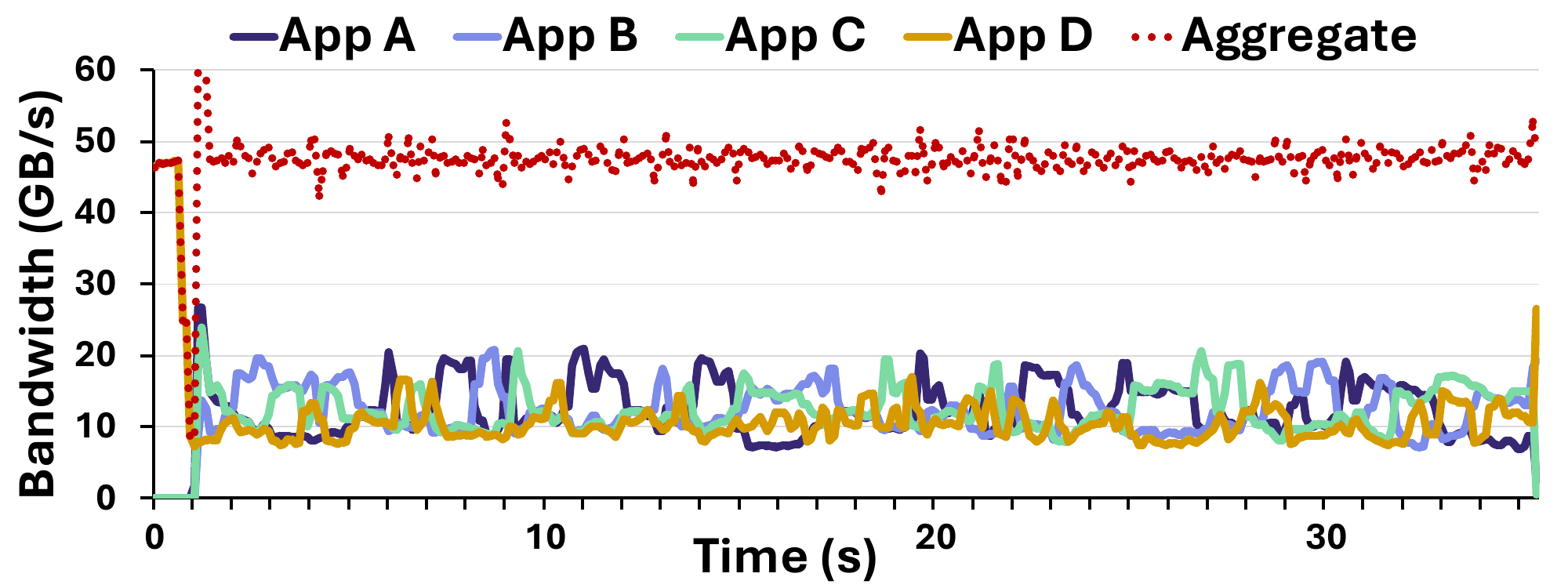}
    \caption{GPU-initiated transfer bandwidth timeline for four concurrent applications.}
    \label{fig:eval:gpu_copy_base}
\end{figure}
\begin{figure*}[ht]
    \centering
     \begin{subfigure}[b]{0.32\textwidth}
         \centering
         \includegraphics[width=\textwidth]{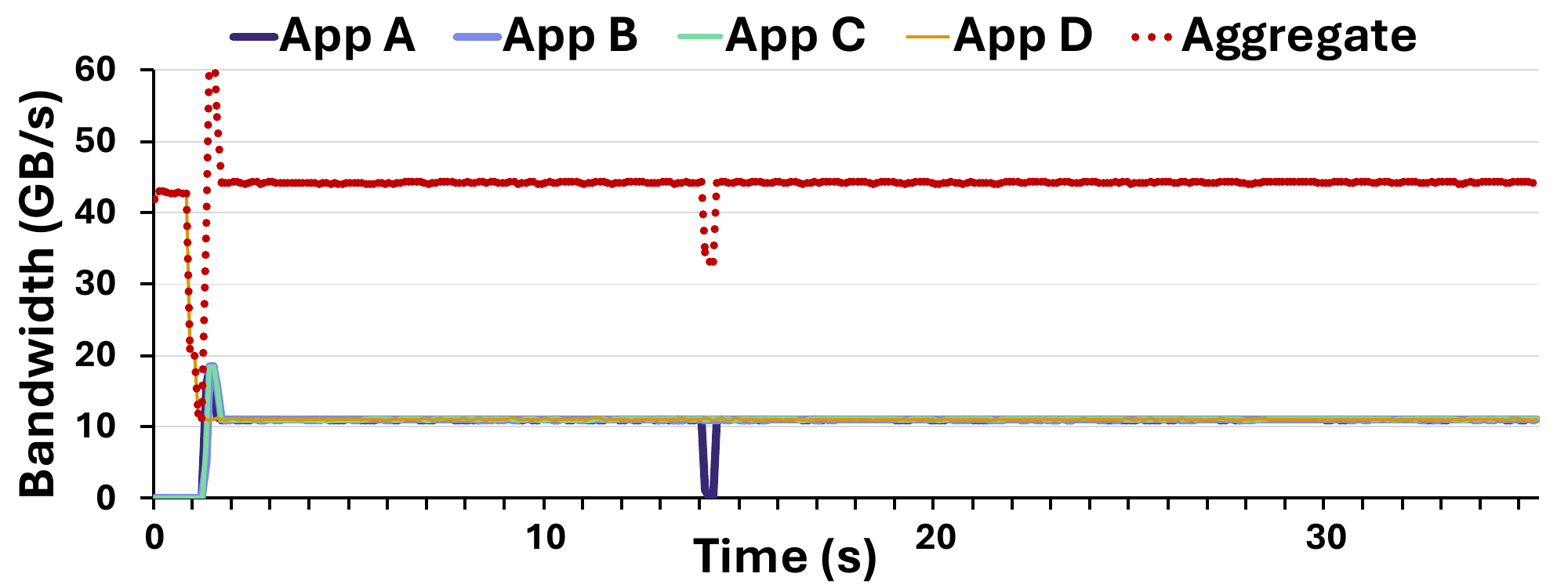}
         \caption{Equal.}
         \label{fig:eval:gpu_copy_equal}
     \end{subfigure}
     \hfill
     \begin{subfigure}[b]{0.32\textwidth}
         \centering
         \includegraphics[width=\textwidth]{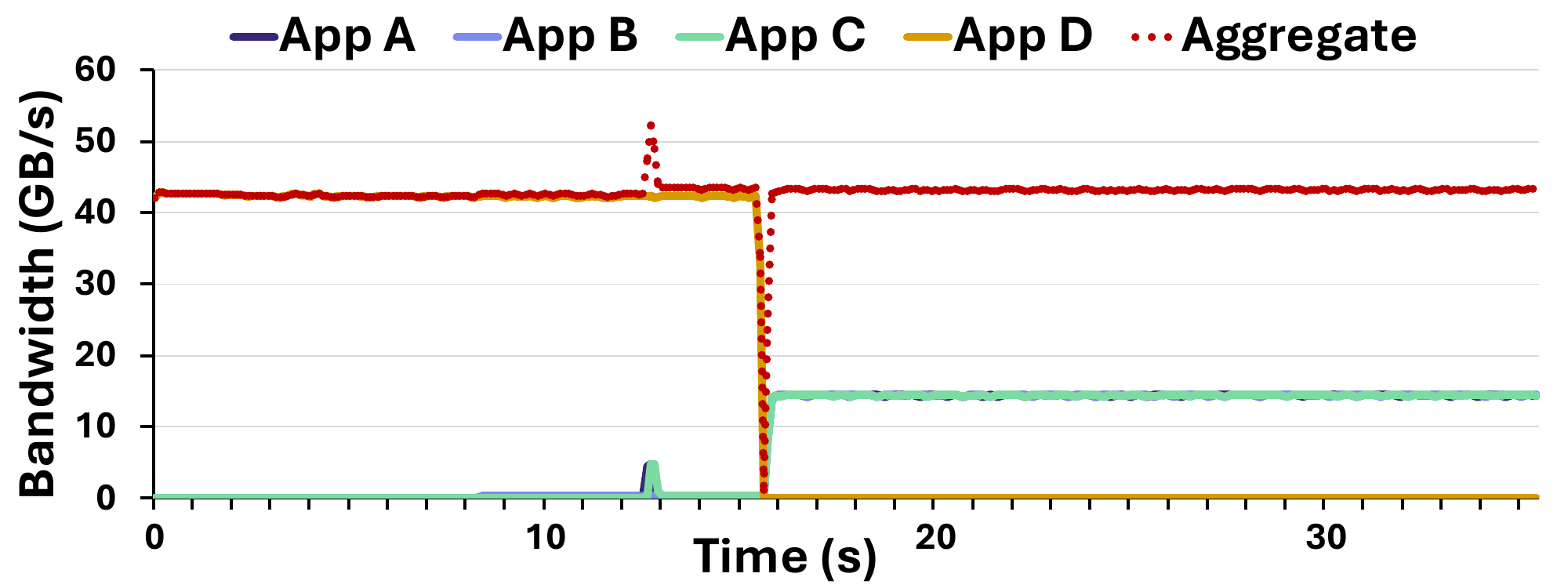}
         \caption{Priority (App D high, others low).}
         \label{fig:eval:gpu_copy_priority}
     \end{subfigure}
     \hfill
     \begin{subfigure}[b]{0.32\textwidth}
         \centering
         \includegraphics[width=\textwidth]{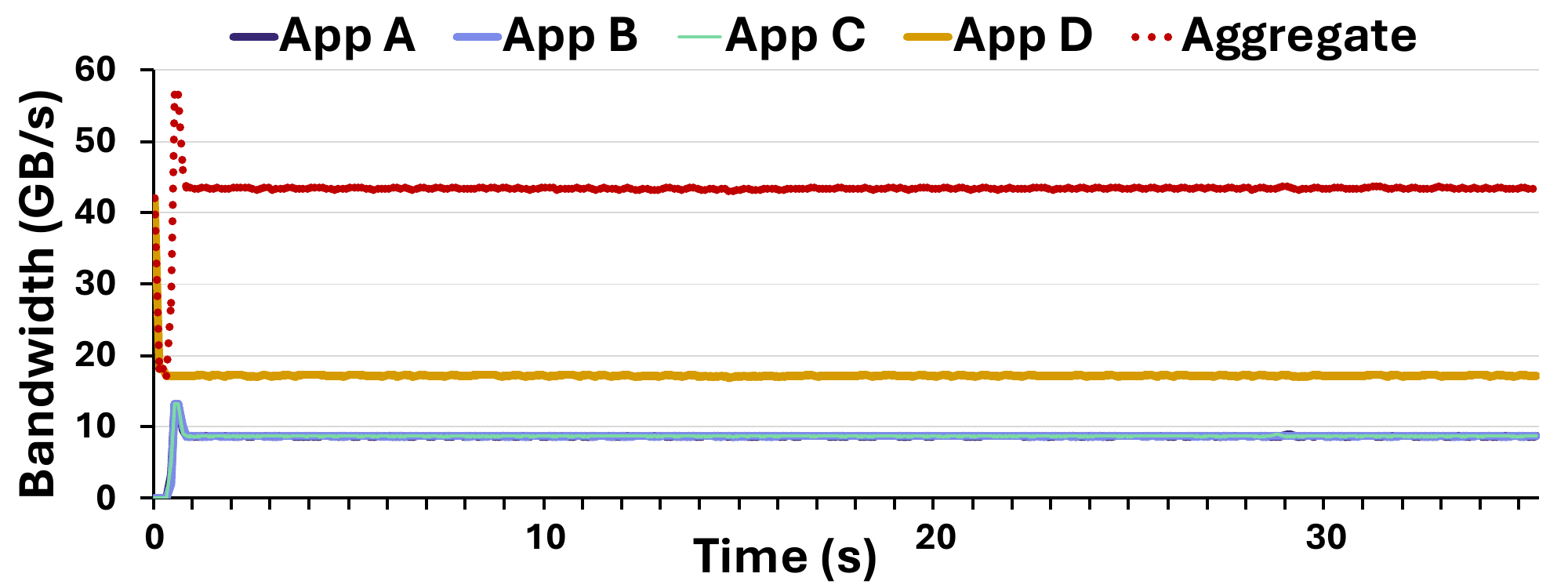}
         \caption{Weighted (1:1:1:2).}
         \label{fig:eval:gpu_copy_weighted}
     \end{subfigure}
    \caption{Bandwidth timeline with \sys{}.}
    \label{fig:eval:gpu_copy}
\end{figure*}

\subsubsection{\sysgpu{}}
We test how well \sysgpu{} is able to arbitrate bandwidth by executing four concurrent applications that perform GPU-initiated transfers, seen in \autoref{fig:eval:gpu_copy_base} and \autoref{fig:eval:gpu_copy}.

In \autoref{fig:eval:gpu_copy_base}, we see that these four apps constantly interfere with each other, causing the bandwidth each application gets to be noisy and varied.
With \sysgpu{}, \autoref{fig:eval:gpu_copy} shows the Equal policy causes the noise to fade, cleanly dividing the bandwidth among the applications.
The Priority policy allows App D to use the majority of the bandwidth. When App D finishes, the bandwidth gets evenly redistributed among the lower priority processes.
Finally, the Weighted policy allows us to split the bandwidth in a ratio we desire, in this case giving App D twice the bandwidth of the other applications.
In all cases, we observe that the bandwidth division achieved with \sysgpu{} matches the expectations of the policy.
This shows that credit gating selectively distributes bandwidth among applications that perform GPU-initiated transfers.

\begin{figure}
    \centering
    \includegraphics[width=0.45\textwidth]{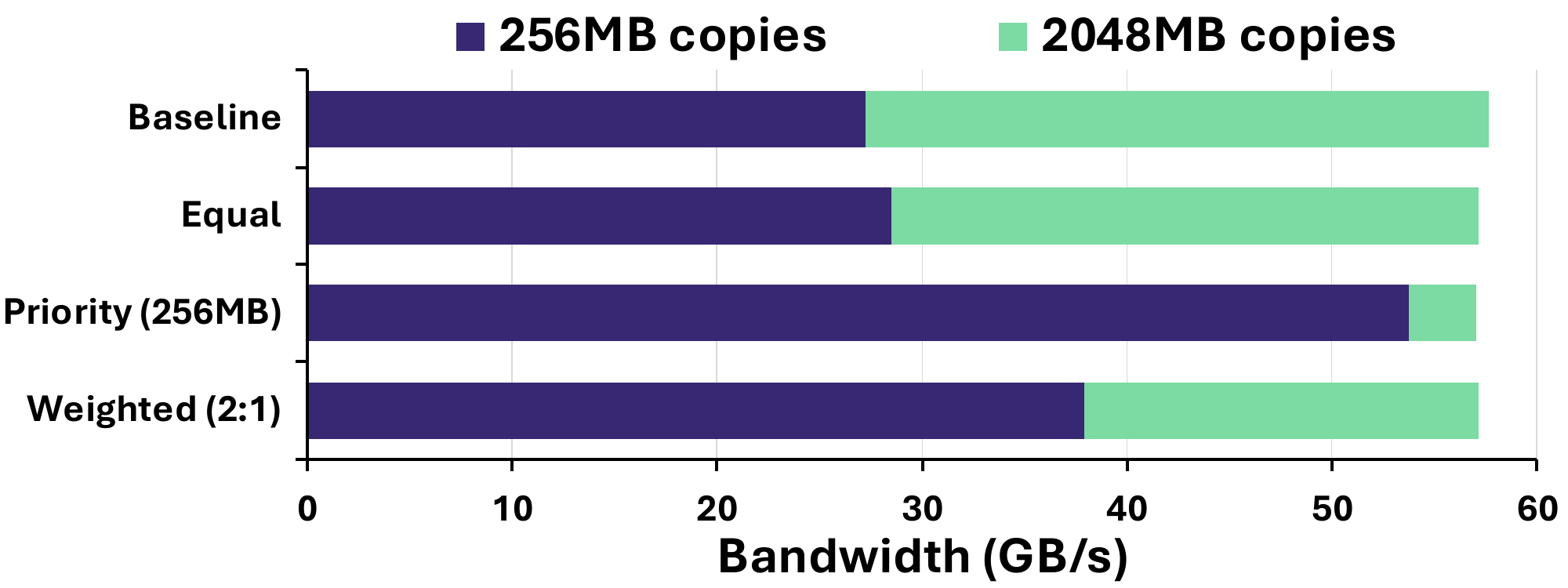}
    \caption{Bandwidth division for two copying processes.}
    \label{fig:eval:cpu_copy}
\end{figure}

\subsubsection{\syscpu}
We evaluate how well \syscpu{} manages PCIe bandwidth with two concurrent processes, one issuing 256MB copies and the other issuing 2048MB copies, seen in \autoref{fig:eval:cpu_copy}. We measure the bandwidth each process gets.

In the baseline, the process issuing 2048MB copies ends up getting \rtodo{12\%} more bandwidth than the one executing 256MB copies.
With \syscpu{}, the Equal policy causes the bandwidth to be divided evenly (\rtodo{$0.3\%$} difference).
When the Priority policy is used, the high priority 256MB process gets \rtodo{94\%} of the available bandwidth.
For the Weighted policy, the bandwidth gets divided in a 2:1 ratio.

This shows that \syscpu{} meets the required arbitration of the policy specified by the user.
The aggregate bandwidth across the two processes with our system is similar to the baseline, showing our arbitrating server has minimal impact.

\begin{figure}
    \centering
    \includegraphics[width=\linewidth]{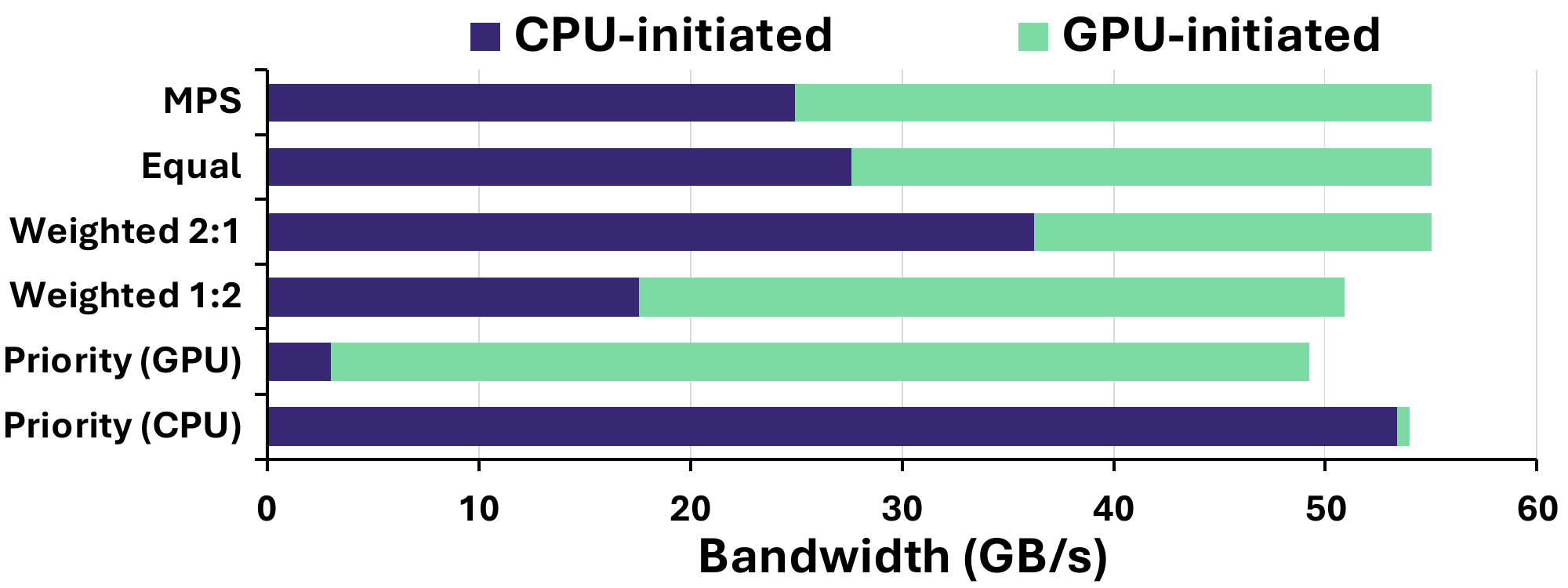}
    \caption{Bandwidth division for concurrent GPU-initiated and CPU-initiated transfer processes.}
    \label{fig:eval:cross_domain}
\end{figure}

\subsubsection{Cross-domain Traffic}\label{subsec:eval:cross_domain}
While we demonstrate that \syscpu{} and \sysgpu{} can both independently arbitrate bandwidth within their domains, an important question is whether \sys{} can arbitrate bandwidth across a set of applications with a mix of both CPU-initiated and GPU-initiated transfers.

For this, we ran a process that performs \gic{} alongside one that performs \cic{} and measured the effective bandwidth of each, seen in \autoref{fig:eval:cross_domain}.
The Equal and Weighted policies divide the bandwidth in the desired ratios, while the Priority policy allows the prioritized application to get the majority of the bandwidth.
\gic{} cannot reach peak PCIe bandwidth (\autoref{subsec:bg:cpu_gpu}), which is why we see the total bandwidth is slightly less when \gic{} has a higher assigned proportion of bandwidth.

\sys{} is able to arbitrate bandwidth across CPU-initiated and GPU-initiated domains, through lazy updates and shared state.
Despite allowing short-term drift and transfer overlapping, the expectations of policies are preserved.

\subsection{\sys{} Design Aspects} \label{subsec:eval:design_ablation}

\begin{figure}
    \centering
    \begin{subfigure}[b]{0.4\textwidth}
         \centering
        \includegraphics[width=\linewidth]{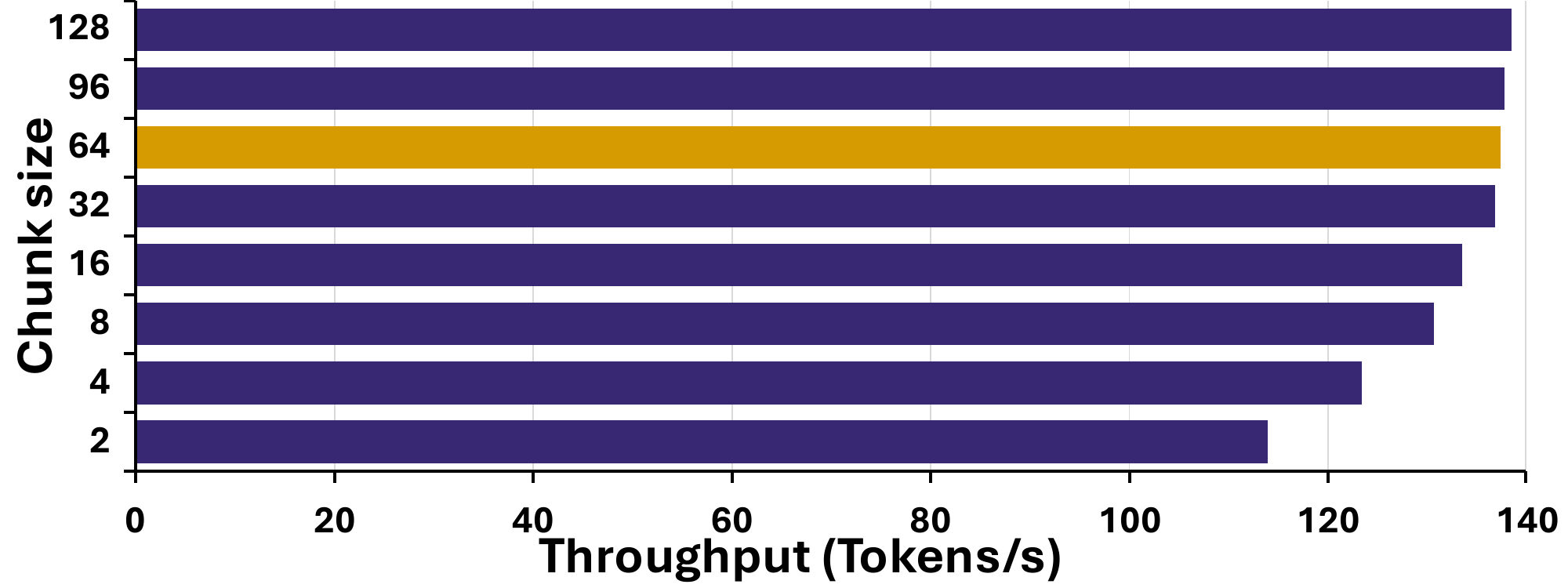}
         \caption{Isolated FlexGen varying chunk size.}
         \label{fig:eval:chunk_size}
     \end{subfigure}
     \begin{subfigure}[b]{0.4\textwidth}
         \centering
        \includegraphics[width=\linewidth]{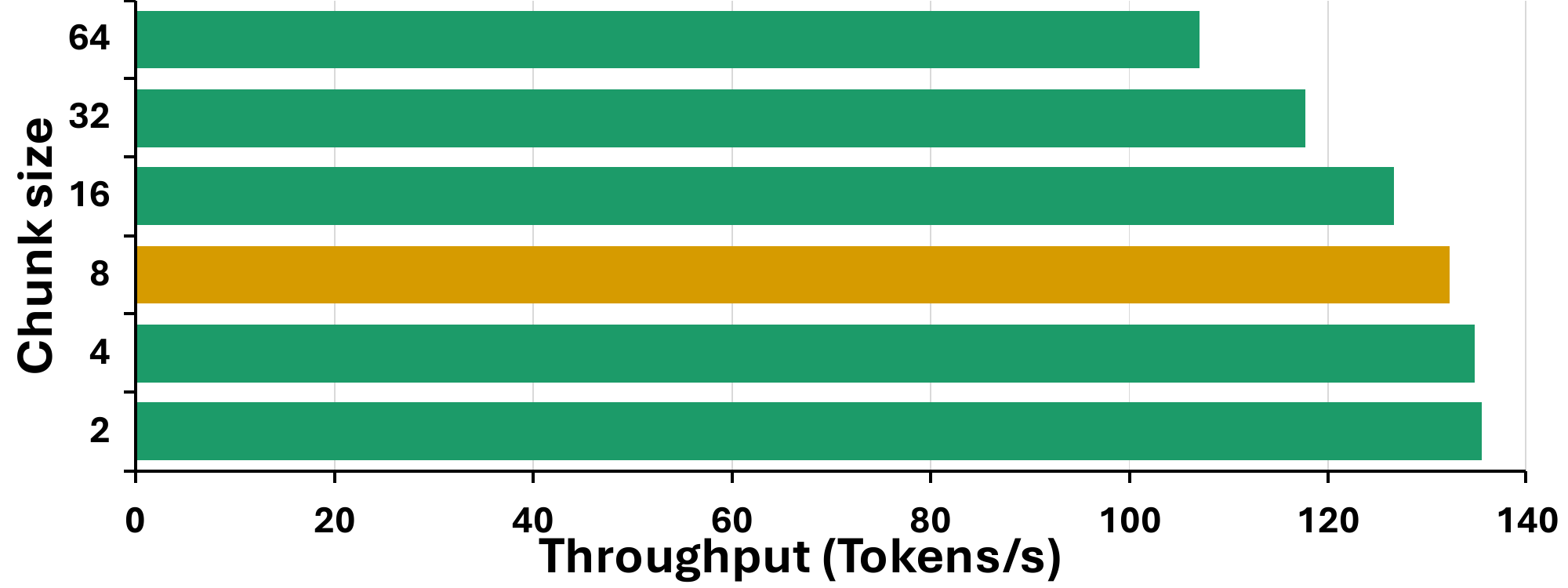}
         \caption{Co-located high-priority FlexGen varying low priority chunk size.}
         \label{fig:eval:lp_chunk_size}
     \end{subfigure}
    \caption{Impact of chunk size on FlexGen decode throughput.}
    \label{fig:eval:chunk_eval}
\end{figure}

\subsubsection{\syscpu{} Chunk Sizes}\label{subsec:eval:chunking}
In \autoref{sec:design:cpu:server} we discussed how \syscpu{} breaks transfers into chunks, providing the server fine-grained request interleaving.

In \autoref{fig:eval:chunk_eval} we empirically identify appropriate chunk sizes.
We first ran FlexGen alone, changing the chunk size our server used, and measured the throughput of the decode phase where the majority of PCIe transfers occur (\autoref{fig:eval:chunk_size}). We see for small chunk sizes (<32MB), FlexGen's performance is below peak, as the overheads of DMA setup intervene.
Our system uses a default chunk size of 64MB, which allows for near-peak performance (within 1\%).

We also ran FlexGen in high priority mode, alongside a process that continually copied data (\autoref{fig:eval:lp_chunk_size}).
As the low priority chunk size increases, FlexGen ends up dropping in performance as its transfers get queued longer.
The low priority chunk size must strike a balance where it does not hog the PCIe for too long, but also effectively uses the PCIe if running in isolation.
We select \rtodo{8MB} as the compromise, allowing FlexGen to retain high performance, but also letting the low priority process get within 5\% of peak PCIe usage.

\begin{figure}
    \centering
    \begin{subfigure}[b]{0.4\textwidth}
         \centering
        \includegraphics[width=\linewidth]{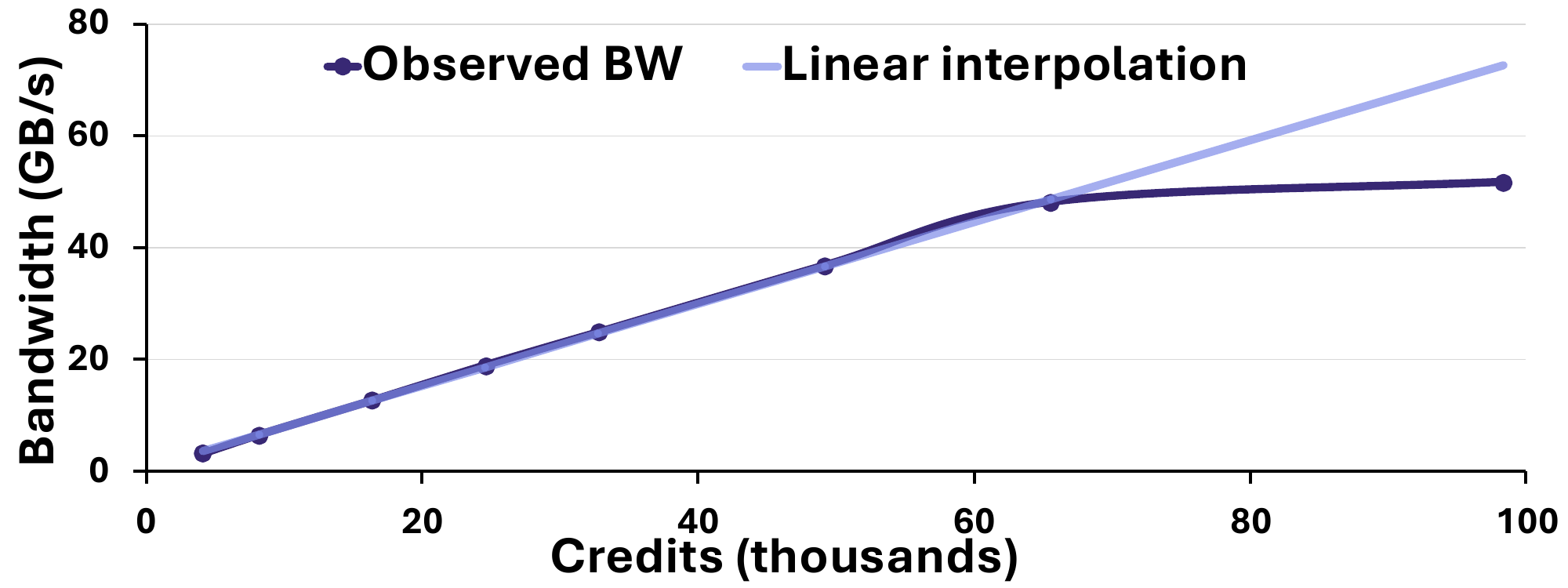}
         \caption{GPU memory to CPU memory.}
         \label{fig:eval:credits_d2h}
     \end{subfigure}
     \begin{subfigure}[b]{0.4\textwidth}
         \centering
        \includegraphics[width=\linewidth]{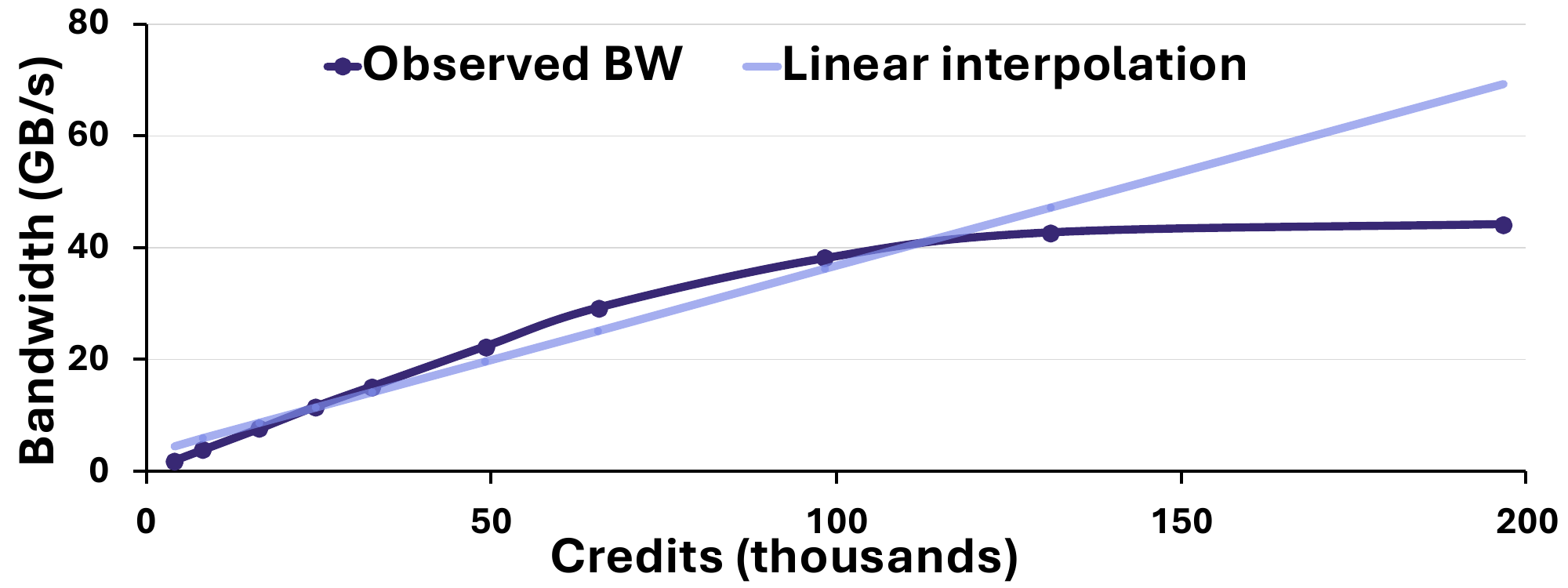}
         \caption{CPU memory to GPU memory.}
         \label{fig:eval:credits_h2d}
     \end{subfigure}
    \caption{Bandwidth versus credits for GPU-initiated transfers.}
    \label{fig:eval:credits}
\end{figure}
\subsubsection{\sysgpu{} Credits}
We use credits as a control for bandwidth in \sysgpu{}. By adjusting credits, we expect the bandwidth allocated across processes to proportionately change.

To test this, we plot the amount of credits allocated to a process against the bandwidth that the process could achieve when performing GPU-initiated transfers, seen in \autoref{fig:eval:credits}.

For both GPU to CPU transfers and vice-versa, we see that the bandwidth scales roughly linearly with the number of credits allotted then saturates.
CPU to GPU transfers initiated by the GPU take a full round trip across PCIe, as the GPU must send the request to CPU then gather the data back.
This causes the bandwidth to be more curved.
We select 64k and 128k credits for GPU to CPU and CPU to GPU respectively, which allows for near-peak bandwidth.

\begin{figure}
    \centering
    \includegraphics[width=\linewidth]{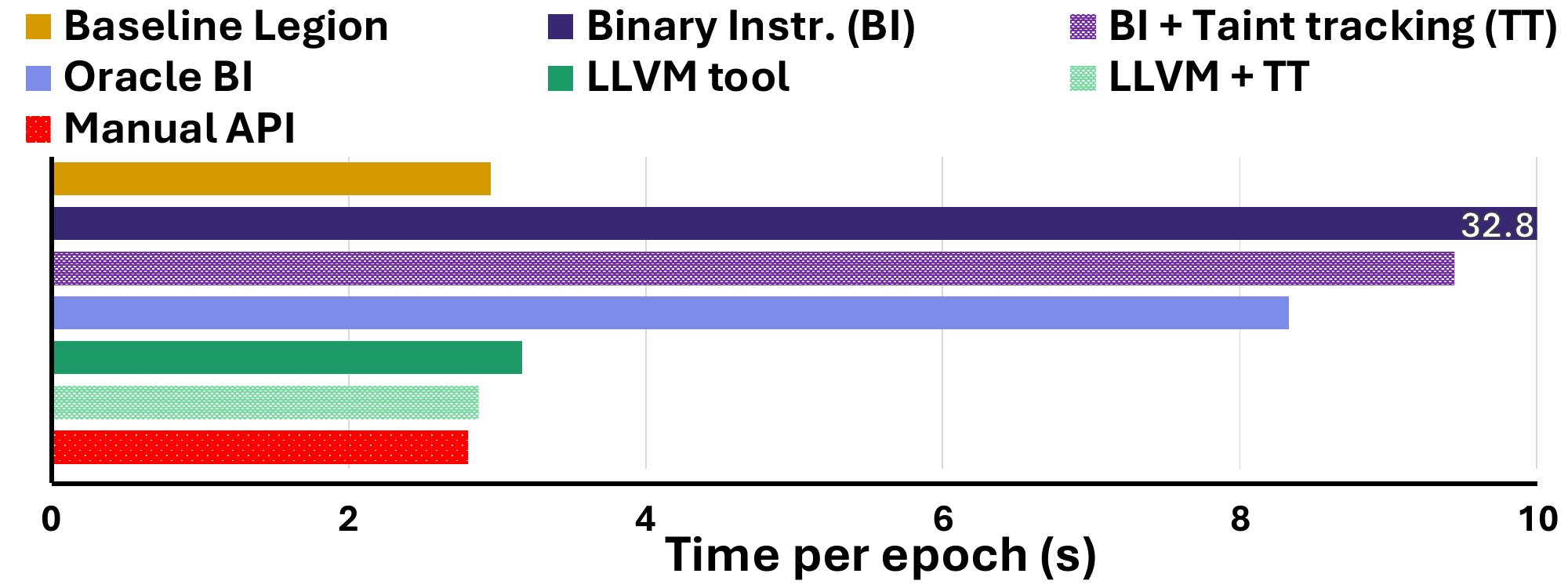}
    \caption{Legion performance with credit gating methods.}
    \label{fig:eval:gpu_credits}
\end{figure}

\subsubsection{Methods of Credit Gating}\label{subsec:eval:credit_methods}
In prior evaluation, we used our LLVM tool with taint tracking for credit gating of \sysgpu{}, as described in \autoref{subsec:design:taint_tracking}. 

We now analyze the different methods of credit gating we provide and their relative performance by running them with Legion, shown in \autoref{fig:eval:gpu_credits}.
Recall that \gic{} accesses resemble normal GPU memory accesses at the ISA level.
We must credit gate only the accesses that are really to CPU memory.
We do this by employing taint tracking techniques.

The baseline Legion without any gating takes around \rtodo{3} seconds per training epoch.
When using NVBit~\cite{nvbit:Micro:2019}, NVIDIA's binary instrumentation tool, to naively inject credit gating for every memory access, this shoots up to \rtodo{32.8} seconds, \rtodo{$11\times$} as much.
By applying taint tracking to avoid injecting gating for memory accesses we can prove do not touch CPU memory, we are able to reduce that to \rtodo{9.4} seconds; unfortunately, still a considerable overhead.
We further measured the performance with oracle binary instrumentation that injected empty functions only at accesses pre-recorded as touching CPU memory.
This also had a significant overhead taking \rtodo{8.3} seconds, despite not doing taint analysis nor injecting functions doing any real work.
This shows the majority of the overhead comes from using binary instrumentation and not from our credit gating.
If this gets improved in the future, our NVBit-based tool could become a viable method for credit gating.

As an alternative, an LLVM compilation pass allows us to insert credit gating without the dynamic overheads of instrumentation.
The LLVM tool in the graph shows this, where every memory access has a check to see whether the address is to host memory, taking \rtodo{3.2} seconds per epoch, significantly better than binary instrumentation.
By applying our taint analysis on top of this, we reduce the number of host checks, causing the epoch time to match the baseline.
This includes the overhead of \sys{}'s 32 monitor threads, showing that their performance impact is negligible.

We also manually wrote a function in Legion which used \sys{}'s API for credit gating and transfer.
Surprisingly, this beat the baseline, taking \rtodo{2.8} seconds per epoch.
Legion has each GPU thread fetch a single 4-byte value, while our V + ILP + BLP transfers (\autoref{subsec:design:gpu_copy}) issue wider loads with more accesses in flight, so the fetch has better bandwidth utilization.

\section{Related Work}
To the best of our knowledge, there is no existing work that manages PCIe bandwidth for fine-grained loads/stores issued by GPU threads.
GPU-initiated data movement is important for small transfers, with advances in storage~\cite{GPUDirectStorage, BaM:ASPLOS:2023, gpm:asplos:2022, copilotio:osdi:2026, cam:icde:2025, sbp:asplos:2023} and networking~\cite{gic:sc:2024, gpushmem:ppopp:2020, gic:arxiv, cc:arxiv:2026} methods improving throughput.
\sys{} provides methods that could extend to these domains, providing arbitration for different types of accesses.

The work on the DMA-side largely offers coarse-grained or binary QoS.
GUST~\cite{GUST:CIDR:2026} classifies applications into PCIe-intensive and compute-intensive categories, prioritizing transfers of PCIe-intensive applications.
Baymax~\cite{Baymax:ASPLOS:2016} similarly enforces binary QoS guarantees by splitting applications into user-facing, which carry a strict latency target, and throughput-oriented applications, which have no QoS requirement.
Neither provides finer-grained priorities among applications within a category, nor allows users to provide process-level priorities.
CuMAS~\cite{cumas:ICS:2016} reorders call sequences of transfers and kernel calls to maximize overlap, with no application priority at all.
We instead provide a mechanism for arbitrary prioritization or partitioning of PCIe bandwidth among applications.

Other work~\cite{MIG_PCIe:HPCAsia:2025, gandiva:OSDI:2018} uses cluster-level scheduling to avoid co-locating applications that heavily use a specific resource (like PCIe).
Such higher-level scheduling is orthogonal to our target.
Intra-device schedulers~\cite{orion:eurosys:2024, lithos:sosp:2025} focus on memory and compute overlap.
By providing tools to arbitrarily prioritize or partition PCIe traffic, we enable schedulers to exert finer-grained control over application interference.

\section{Conclusion}

We present \sys{}, a dynamic arbitration layer that manages PCIe bandwidth across co-located GPU applications.
\sysgpu{} gates GPU-initiated accesses using credit pools and lightweight monitor GPU threads that provision bandwidth at microsecond scales.
\syscpu{} uses a server process that arbitrates PCIe requests from different applications while preserving CUDA stream semantics.
\sys{} allows a latency-critical DLRM inference engine to be co-located with a GNN training framework, speeding up p50 and p99 inference latencies by \rtodo{$1.9\times$} and \rtodo{$3.8\times$} compared with MPS co-location.



\bibliographystyle{plain}
\bibliography{references.bib}

\end{document}